\documentclass[12pt]{article}

\usepackage[T1]{fontenc}
\usepackage[utf8]{inputenc}

\usepackage[top=20mm, bottom=20mm, left=25mm, right=25mm]{geometry}
\usepackage{amsmath, amssymb, amsfonts, amsthm}
\usepackage[colorlinks=true, linktoc=all, linkcolor=black, citecolor=red, urlcolor=blue]{hyperref}
\usepackage{BOONDOX-cal} 

\numberwithin{equation}{section}
\usepackage{tikz}
\usetikzlibrary{shapes.misc, decorations.markings}
\tikzset{
  every picture/.style={baseline=(current bounding box.center)}
  ,bullet/.style={fill, circle, inner sep=1pt}
  ,bigbullet/.style={fill, circle, minimum size=4pt}
}

\usepackage[backend=biber, maxnames=6, giveninits, backref, sorting=none, style=numeric-comp, defernumbers=true]{biblatex}
\DefineBibliographyStrings{english}{
  backrefpage = {p.},
  backrefpages = {pp.},
}
\renewbibmacro*{doi+eprint+url}{%
  \printfield{eprint}%
  \newunit\newblock
  \iffieldundef{eprint}
    {\printfield{doi}%
     \newunit\newblock
     \iffieldundef{doi}
       {\usebibmacro{url+urldate}}
       {}}
    {}%
}\renewbibmacro*{in:}{%
  \ifboolexpr{
    test {\iffieldundef{journaltitle}}
    and
    test {\iffieldundef{booktitle}}
    and
    test {\iffieldundef{maintitle}}
  }
    {}
    {\printtext{\bibstring{in}\intitlepunct}}}
  \defbibenvironment{publist}
  {\begin{itemize}
      \setlength{\itemsep}{2\baselineskip}
      \setlength{\parskip}{0pt}
      \setlength{\parsep}{0pt}
    }
    {\end{itemize}}
  {\item[\textbullet\ \mkbibbrackets{\printfield{labelnumber}}]}

\newcommand{\RepOn}{\underline{\operatorname{Rep}} \, O(n)}
\newcommand{\hatRepOn}{\widehat{\operatorname{Rep}} \, O(n)}
\newcommand{\RepOdotn}{\underline{\operatorname{Rep}} \, \mathcal{O}_\bullet(n)}
\newcommand{\hatRepOdotn}{\widehat{\operatorname{Rep}} \, \mathcal{O}_\bullet(n)}

\begin{document}

\section*{}
\begin{flushleft}
  {\bfseries\sffamily\Large 
    Extended $O(n)$ symmetry and correlation functions of loop models
    \vspace{1.5cm}
    \\
    \hrule height .6mm
  }
  \vspace{1.5cm}

  {\bfseries\sffamily 
    Paul Roux, Jesper Lykke Jacobsen, Hubert Saleur
    \\
  }
  \vspace{4mm}

 {\textit{\!\!
(JJ, HS) Institut de physique théorique, CEA, CNRS,
Université Paris-Saclay \vspace{2mm}
\\
(JJ) Laboratoire de Physique de l'École Normale Supérieure, ENS, Université PSL, \\ \hspace{1.65cm}  CNRS, Sorbonne Université, Université Paris Cité, Paris, France
\\
(HS) Department of Physics and Astronomy, University of Southern California, Los Angeles
\\
(PR) SISSA and INFN, via Bonomea 265, 34136 Trieste, Italy
}}

  \vspace{4mm}

  {\textit{E-mail:} \texttt{
      jesper.jacobsen@phys.ens.fr
      paul.roux@phys.ens.fr,
      hubert.saleur@ipht.fr
    }}
\end{flushleft}
\vspace{7mm}

{\noindent\textsc{Abstract:}

  \vspace{2mm}
  \noindent

  We construct an operator formalism to compute correlation functions of the $O(n)$ loop
  model. Contrary to other known CFTs, in loop models correlation functions cannot be deduced
  from sphere three-point functions, due to additional factors entering the decomposition into
  conformal blocks.

  We show that this can be seen as a consequence of the global symmetry of the model, which is
  strictly larger than $O(n)$, and is not left-right factorized. We derive a formula for the
  four-point structure constants, expressed in terms of projectors on the irreducible
  representations of the extended global symmetry. We show on several examples that our formula
  agrees with previous numerical bootstrap results.

}

\clearpage
  
\section*{Notations}
\addcontentsline{toc}{section}{Notations}
\renewcommand{\theequation}{\arabic{equation}}

We use the following notations:
\begin{itemize}
\item The letters $L, M$ denote the perimeter and length of cylindrical lattices. The letter $M$
  is also used to denote a combinatorial map.
\item The weight of contractible loops is denoted $n$.
\item We denote $\mathfrak{C}_c = \operatorname{Vir} \oplus \operatorname{Vir}$ the conformal algebra at central
  charge $c$
\item We parametrise the central charge as
  \begin{align}
    \label{eq:c}
    c = 13 - 6\beta^2 - 6\beta^{-2} \ ,
  \end{align}
  and assume that $\beta^2 \notin \mathbb{Q}$, unless otherwise specified.
\item We parametrise the conformal dimensions in terms of a momentum $P$. We often use the Kac
  parametrisation of $P, \Delta$ to express them in terms of indices $r, s$:
  \begin{align}
  \label{eq:76}
  \Delta(P) = P^2 - P^2_{(1, 1)} \  , \quad P_{(r, s)} = \frac{1}{2}(\beta r - \beta^{-1} s) \ , \quad \Delta_{(r, s)} = \Delta(P_{(r, s)})
    \ .
  \end{align}
\item We denote $\mathcal{C}_{(r, s)}$ the modules of the conformal algebra that appear in loop
  models. The module $\mathcal{C}_{(r, s)}$ has highest-weights
  $(\Delta_{(r, s)}, \Delta_{(r, -s)})$
  \begin{itemize}
  \item When $r=0$, the module is diagonal and we sometimes denote
    $\mathcal{C}_{(0, s)} = \mathcal{C}_P$ instead, where $s = 2\beta P$.
  \item When additionally $s + \beta^2 \in \mathbb{N}^{*}$, then since
    $P_{(0, s)} = P_{(1, s+\beta^2)}$, the Verma module of highest-weight $\Delta_{(0, s)}$ is
    degenerate. Then $\mathcal{C}_{(0, s)}$ denotes the degenerate module, in which all null vectors are
    quotiented.
  \item When $r \in \mathbb{N}^{*}, s \in \mathbb{Z}$, the module $\mathcal{C}_{(r, s)}$ is logarithmic. Its structure is
    described in \cite{nr20}.
  \end{itemize}
\item We denote $\mathcal{W}_{(r, s)} = \bigoplus_{n \in \mathbb{Z}} \mathcal{C}_{(r, s+2n)}$ the so-called interchiral module, see \eqref{eq:32}.
\item We denote $uJTL_L(n)$ the unoriented--Jones--Temperley--Lieb algebra, defined by the
  relations \eqref{eq:10}.
\item We denote $\mathcal{W}^{(L)}_{(r, s)}$ the standard modules of $uJTL_L(n)$.
\item We denote fusion products with the symbol $\times$
\item The notation $g_{(r, s)}$ is used to denote morphisms. Their components over a basis
  element indexed by a combinatorial map $M$ is denoted $g_{(r, s)}^M$. The components
  $g^M_{(r, s)}$ are always rational functions of the loop weights.
\item $\operatorname{Hom}(V, W)$ denotes the space of morphisms $V \to W$.
\end{itemize}

\clearpage

\hrule 
\tableofcontents
\vspace{5mm}
\hrule
\vspace{5mm}
\hypersetup{linkcolor=blue!70!black}

\section*{Introduction}
\addcontentsline{toc}{section}{Introduction}

Loop models are a family of statistical models whose configurations are sets of
non-intersecting loops. They can be defined on a lattice, as in the $O(n)$ loop model
\cite{nie82}, or directly in the continuum, for instance as Conformal Loop Ensembles (CLE)
\cite{msw22}. In the following, we denote by $n$ the statistical weight of loops,
parametrised as
\begin{align}
\label{eq:69}
n = -2\cos\pi\beta^2 \  .
\end{align}
We focus on the case $\beta^2 \notin \mathbb{Q}$. The torus partition function of the $O(n)$ loop model
\eqref{eq:1} contains infinitely many characters of the modules $\mathcal{C}_{(r, s)}$ of the conformal
algebra $\mathfrak{C}_c$, where $c(\beta)$ is given in \eqref{eq:c}. This indicates that a CFT describing its
correlation functions in the continuum limit must have an infinite number of primary fields. The
existence of such a local CFT is itself non-trivial, given the non-local nature of the
statistical models. While the probability measure of CLE is conformally invariant \cite{sw12},
constructing conformally invariant correlation functions from this probability law is
difficult. A full construction of correlation functions obeying the Segal axioms, as in
Liouville theory \cite{gkrv20}, has not yet been achieved for loop models. The present work
provides some of the ingredients of this construction.

\subsubsection{Known bootstrap results}

The existence of a CFT description of loop models is well supported by numerical bootstrap
results \cite{gjnrs23, nrj23, rrj25}. In these works, the authors construct solutions to the
bootstrap equations for four-point functions on the Riemann sphere and one-point functions on
the torus using the spectrum of critical loop models. The numerical results show that
correlation functions can be expanded in a basis of conformal blocks, a strong sign that
correlation functions obey local conformal Ward identities. Moreover, the space of solutions of
the bootstrap equations has a natural basis indexed by combinatorial objects called
combinatorial maps, see section \ref{subsec:cmaps}. In this basis, the expansions over conformal
blocks involve non-trivial algebraic coefficients $g_{(r, s)}$:
\begin{subequations}
  \label{eq:36}
  \begin{align}
    \left\langle V_1 V_2 V_3 V_4 \right\rangle^M &= \sum_{(r, s)} \frac{C_{12(r, s)} C_{(r,
                                         s)34}}{C_{\text{id}(r, s)(r, s)}} g^M_{(r, s)}
                                         \mathcal{G}^{\left\langle V_1V_2V_3V_4 \right\rangle^{\mathbb{S}}}_{(r, s)}(x) \ , \\
    \left\langle V_1 \right\rangle^M &= \sum_{(r, s)} \frac{C_{1(r, s)(r, s)}}{C_{\text{id}(r, s)(r, s)}} g_{(r,
                             s)}^M(n) \mathcal{G}^{\left\langle V_1 \right\rangle^{\mathbb{T}}}_{(r, s)}(x) \ .
  \end{align}
\end{subequations}
Here $x$ denotes the conformal modulus of the surface, that is the cross-ratio or the modular
parameter $\tau$ of the torus, $C_{123}$ denotes the three-point structure constant \eqref{cref},
$M$ is one of the combinatorial maps associated to the correlation function, and $\mathcal{G}$ are linear
combinations of non-chiral Virasoro conformal blocks, called interchiral blocks \cite{nrj23,
  rrj25}.

While numerical bootstrap studies have so far been limited to sphere four-point and torus
one-point functions due to the difficulty of computing the conformal blocks, our approach can be
naturally generalised to $N$-point correlation functions on surfaces of arbitrary genus, as we
discuss around \eqref{eq:81}.

\subsubsection{Global symmetry, OPEs and spectrum multiplicities}

In a local CFT with a converging Operator Product Expansion (OPE), factors such as the
$g_{(r,s)}$ would generally arise if the channel field $V_{(r, s)}$ has a multiplicity
$m \in \mathbb{N}$, with
\begin{align}
\label{eq:70}
  \frac{C_{12(r, s)} C_{(r,
  s)34}}{C_{\text{id}(r, s)(r, s)}} g^M_{(r, s)}(n)
  = \sum_{i=1}^m  \frac{C_{12(r, s)^i} C_{(r, s)^i34}}{C_{\text{id}(r, s)^i(r, s)^i}} \ .
\end{align}
This is for instance the case in WZW models \cite{DiFrancesco:1997nk}. In this paper, we show
that in loop models the situation is different: the factors $g_{(r, s)}$ must be attributed to
the presence of a global symmetry, i.e. a symmetry which commutes with the conformal
algebra. Unlike in WZW models, this symmetry is not a local symmetry: the
associated currents are not conserved:
\begin{align}
\label{eq:71}
\partial \bar J = \bar \partial J \neq 0 \ .
\end{align}
These currents come with a multiplicity $\tfrac{1}{2} n(n-1)$, which is the dimension of the adjoint
representation of $O(n)$. They have conformal weights $(\Delta, \bar\Delta) = (1,0)$ and $(0,1)$
respectively, but their derivatives do not vanish \cite{SciPostPhys.16.4.111}.

As a consequence of the expansion \eqref{eq:36}, in loop models, knowledge of four-point and
higher-point correlation functions does not follow from the knowledge of three-point functions:
one has to additionnally compute the factors $g^M_{(r, s)}$. We provide a formula for the case
of four-point functions in \eqref{eq:57}, which can be generalised to general higher correlation
functions \eqref{eq:81}. Intuitively speaking, the factor $g^M_{(r, s)}$ encodes the
dimension of the overlap between the representation of the global symmetry carried by the
channel field and the representations carried by the external fields. More precisely, we will
see below that \eqref{eq:57} expresses $g^M_{(r, s)}$ as
\begin{align}
\label{eq:74}
g^M_{(r, s)} = \left\langle v_1 \times v_2 | P_{2r}(e^{i \pi s}) | v_3 \times v_4 \right\rangle \ ,
\end{align}
where $P_{2r}(e^{i \pi s})$ is a projector onto the irreducible representation carried by the
channel field $V_{(r, s)}$, $v_i$ are the vectors of the global symmetry carried by the external
fields $V_i$, and $| v \times w \rangle$ denotes the fusion of Temperley--Lieb diagrams
defined in \cite{im25}.

\section{Symmetry of the $O(n)$ model}
\label{sec:spec}
\renewcommand{\theequation}{\thesection.\arabic{equation}}

In the bootstrap approach to CFT, a key role is played by the space of states, also known as the
spectrum. Unlike in minimal models, where modular invariance of the partition function is
sufficient to determine the spectrum, the only known way to derive the spectrum of loop models
is to take the critical limit of a lattice discretisation of the model. This was done in
\cite{fsz87} by taking the critical limit of the torus partition function:
\begin{align}
\label{eq:1}
  Z(\tau) = \sum_{r \in \frac{1}{2} \mathbb{N}} \sum_{s \in \frac{1}{r} \mathbb{Z} \cap (-1, 1]} \chi_{(r, s)}(\tau) g^0_{(r, s)}(n) \ ,
\end{align}
where $\tau$ is the modulus of the torus, $\chi_{(r, s)}(\tau)$ are the characters of the modules
$\mathcal{W}_{(r, s)}$ of the conformal algebra, and the superscript $0$ indicates the empty combinatorial
map. The coefficients $g^0_{(r, s)}$ are polynomial in the loop weight $n$. In the term $r=0$,
the sum over $s$ runs over $s \in \mathbb{N}^{*} - \beta^2$, i.e. the family of degenerate diagonal modules.

The partition function \eqref{eq:1} suggests that the conformal states of the CFT carry
representations $\Lambda_{(r, s)}$ of a global symmetry algebra, of dimensions
$\dim \Lambda_{(r, s)} = g^0_{(r, s)}(n)$. We explain below that the global symmetry is also a
symmetry of the discrete spin chain. This allows us to understand the symmetry in a constructive
setup, using Schur--Weyl duality on the finite-dimensional space of states of the spin
chain. This reveals that the global symmetry is larger than the global $O(n)$ symmetry. The
representations of this global symmetry algebra can be conveniently described using category
theory. Following \cite{br19} we show how this language allows to make sense of the symmetry at
arbitrary $n$.

\subsection{\texorpdfstring{$O(n)$}{O(n)} symmetry}
\subsubsection{Dense \texorpdfstring{$O(n)$}{O(n)} spin chain}

There are many lattice models in the universality class of the $O(n)$ loop model. We consider
the quantum spin chain defined by the following space of states and Hamiltonian:
\begin{align}
\label{eq:2}
\mathcal{S}_L = [1]^{\otimes L} \ , \quad H = - x \sum_{i=1}^L e_i \ ,
\end{align}
where $[1] = \mathbb{R}^n$ denotes the fundamental representation of $O(n)$, and $e_i$ contracts the
spins at sites $i, i+1$ and creates a pair of free indices:
\begin{align}
\label{eq:3}
e_i | \sigma_1 \rangle_i \otimes | \sigma_2 \rangle_{i+1} = (\sum_{a=1}^n \sigma_1^a \sigma_2^a) \sum_{b=1}^n | b \rangle_i \otimes | b \rangle_{i+1} \ .
\end{align}
Here, $| a \rangle$, $a=1, \dots, n$ denotes an orthonormal basis of $\mathbb{R}^n$, and
$\sigma^a$ denotes the components of $| \sigma \rangle$ in this basis. We use periodic boundary conditions, i.e.
$| \sigma \rangle_{L+1} = | \sigma \rangle_1$. The Hamiltonian of \eqref{eq:2} has a global $O(n)$ symmetry, i.e.
\begin{align}
\label{eq:4}
\forall g \in O(n), \  [H, g] = 0 \  ,
\end{align}
where $O(n)$ acts on the spin chain as
\begin{align}
\label{eq:5}
g \cdot (| \sigma_1 \rangle \otimes \dots \otimes | \sigma_L \rangle) = g | \sigma_1 \rangle \otimes \dots \otimes g | \sigma_L \rangle \ .
\end{align}
Equivalently, the Hamiltonian commutes with the action of the Lie algebra $\mathfrak{o}(n)$, which acts as
\begin{align}
\label{eq:14}
g \cdot (| \sigma_1 \rangle \otimes \dots \otimes | \sigma_L \rangle) = \sum_{i = 1}^L | \sigma_1 \rangle \otimes \dots \otimes g | \sigma_i \rangle \otimes \dots \otimes | \sigma_L \rangle \ .
\end{align}
The spin chain \eqref{eq:2} is called the dense $O(n)$ spin chain.

\subsubsection{Diagrams and \texorpdfstring{$O(n)$}{O(n)}-invariant morphisms}

Operators acting on $\mathcal{S}_L$ that commute with the action of $O(n)$ can conveniently be
represented by Brauer diagrams; see \cite{cvi08} for a review. We first introduce
the contraction and creation operators acting on sites $i, i+1$:
\begin{align}
\label{eq:6}
  &C_i : [1] \otimes [1] \to \mathbb{R} \ , \quad | \sigma_1 \rangle_i \otimes | \sigma_2 \rangle_{i+1} \mapsto \sum_a \sigma_1^a \sigma_2^a
  \quad = \quad \begin{tikzpicture}
    \node[bullet] at (0, 0) {}; 
    \node[below] at (0, 0) {$_{i}$};
    \node[bullet] at (1, 0) {};
    \node[below] at (1, 0) {$_{i+1}$};
    \draw (0, 0) to[out=90, in=90] (1, 0);
  \end{tikzpicture} \quad , \\
  &C^{\dagger}_i : \mathbb{R} \to [1] \otimes [1] \ , \quad x \mapsto x \sum_a | a \rangle_i \otimes | a \rangle_{i+1}
  \quad \quad \  \  \, = \quad \begin{tikzpicture}
    \node[bullet] at (0, 0) {};
    \node[above] at (0, 0) {$_{i}$};
    \node[bullet] at (1, 0) {};
    \node[above] at (1, 0) {$_{i+1}$};
    \draw (0, 0) to[out=-90, in=-90] (1, 0);
  \end{tikzpicture} \quad .
\end{align}
Finally, a line between the top and bottom rows represents the propagation of an index from one site to another:
\begin{align}
\label{eq:12}
E_{ij} : | \sigma \rangle_i \mapsto | \sigma \rangle_j = \begin{tikzpicture}[scale = 0.5]
  \node[bullet] at (0, 0) {};
  \node[bullet] at (1, 2) {};
  \node[below] at (0, 0) {$_i$};
  \node[above] at (1, 2) {$_j$};
  \draw (0, 0) to[out=90,in=-90] (1, 2);
\end{tikzpicture} \ .
\end{align}
In general, a Brauer diagram is a perfect matching between a bottom row of $L$ sites and a top
row of $L'$ sites. Below is an example of a Brauer diagram with 3 bottom sites and 5 top sites:
\begin{align}
\label{eq:7}
  \begin{tikzpicture}[scale=0.4]
    \foreach \i in {1, ..., 3} {
      \node[bullet] at (\i, 0) {};
    }
    \foreach \i in {0, ..., 4} {
      \node[bullet] at (\i, 2) {};
    }
    \draw (1, 0) to[out=90, in=-90] (4, 2);
    \draw (2, 0) to[out=90, in=90]  (3, 0);
    \draw (0, 2) to[out=-90,in=-90] (2, 2);
    \draw (1, 2) to[out=-90,in=-90] (3, 2);
  \end{tikzpicture}
\end{align}
Each diagram represents a composition of operators $C_i, C^{\dagger}_i, E_{ij}$, thus commutes with
$O(n)$. Conversely, the set of diagrams is a basis of the space of operators
$\mathcal{S}_L \to \mathcal{S}_{L'}$ which commute with $O(n)$. When $L=L'$ in particular, these morphisms form an
algebra called the Brauer algebra $B_L(n)$. The operators $e_i$ in particular are elements of
the Brauer algebra:
\begin{align}
  e_i \quad = \quad \begin{tikzpicture}[scale=0.5]
    \foreach \i in {1, 3, 4, 5, 6, 8} {
      \node[bullet] at (\i, 0) {};
      \node[bullet] at (\i, 2) {};
    }
    \node at (2, 1) {$\dots$};
    \node at (7, 1) {$\dots$};
    \draw (1, 0) -- (1, 2);
    \draw (3, 0) -- (3, 2);
    \draw (6, 0) -- (6, 2);
    \draw (8, 0) -- (8, 2);
    \draw (4, 0) node[below] {$_i$} to[out=90, in=90, looseness=2] (5, 0) node[below] {$_{i+1}$};
    \draw (4, 2) to[out=-90, in=-90, looseness=2] (5, 2);
  \end{tikzpicture} \ .
\end{align}

\subsubsection{Schur--Weyl duality}

We have seen that the commutant of the action of $O(n)$ on $\mathcal{S}_L$ is the image of the Brauer
algebra. Conversely, the commutant of the action of the Brauer algebra is the image of
$O(n)$. We can thus use Schur--Weyl duality to obtain the following decomposition of the space of
states of the spin chain \cite{ram95}:
\begin{align}
\label{eq:8}
\mathcal{S}_L \underset{B_L(n) \times O(n)}= \bigoplus_{r = \left\{ \frac{L}{2} \right\}}^{\frac{L}{2}} \bigoplus_{\substack{\lambda \vdash 2r \\ \lambda'_1
  + \lambda_2' \leq n}} B^{(L)}_{\lambda} \otimes \lambda \ .
\end{align}
Here, the sum runs over Young diagrams $\lambda$ with $2r$ boxes and at most $n$ boxes in their first
two columns. We use the notation $\{ x \} = x - \lfloor x \rfloor$ for the fractional part of $x$. The modules
$B_{\lambda}$ denote the irreducible modules of the Brauer algebra, and $\lambda$ denote the irreducible
representations of $O(n)$, see \cite{pr_thesis} for a review.

This decomposition allows us to organise the spectrum of the Hamiltonian \eqref{eq:2} into symmetry
sectors. For instance, each eigenvalue of $H$ in $B_{[2]}^{(L)}$ comes with a degeneracy
$\dim [2] = \frac{1}{2} n(n+1) - 1$.

Alternatively, using the standard isomorphism
\begin{align}
\label{eq:34}
\operatorname{Hom}(W, V) \simeq V \otimes W^{*} \ ,
\end{align}
we may thus think of states in $\mathcal{S}_L$ transforming in $B_{\lambda}^{(L)}$ as morphisms
$\lambda \to B_{\lambda}^{(L)}$: the group $O(n)$ acts on the labels carried by the $|\lambda|$ legs of the
diagrams. This interpretation of the decomposition \eqref{eq:8} has the advantage that it
can be generalised to arbitrary $n$, as we explain in section \ref{subsec:nnotinN}.

\subsection{Extended \texorpdfstring{$O(n)$}{O(n)} symmetry}

The multiplicities $\dim \lambda$ obtained in \eqref{eq:8} from the decomposition of the spectrum
under the $O(n)$ symmetry are not the same as the multiplicities $g_{(r, s)}$ obtained from the
computation of the torus partition function. This indicates that the Hamiltonian $H$ of
\eqref{eq:2} has larger degeneracies: eigenvectors
$v_1 \in B_{\lambda_1}, v_2 \in B_{\lambda_2}$ belonging to different $O(n)$ representations can have the same
eigenvalues.

The simplest example of this phenomenon is found for $(r, s) = (\frac{3}{2}, 0)$.  According to
\cite[(2.29d)]{jrs22} $g_{(\frac{3}{2}, 0)} = \dim [3] + \dim[1^3]$. This means that the
eigenvalues of $H$ in $B^{(L)}_{[3]}$ and in $B^{(L)}_{[1^3]}$ coincide. This is explained by the fact
that the actions of $H$ and $u$ on $B_{\lambda}^{(L)}$ can only generate cyclic permutations of the defect
lines, because $H$ and $u$ are made of non-crossing diagrams. Since the representation $[3]$ and
$[1^3]$ have the same behaviour under cyclic permutations, the actions of $H, u$ on these two
modules are identical.

In physical terms, this means that the spin chain of \eqref{eq:2} has a symmetry generated by an
algebra that contains $\mathfrak{o}(n)$ as a proper subalgebra.

\subsubsection{The \texorpdfstring{$uJTL_L(n)$}{uJTL(n)} algebra}

As illustrated by the example of $g_{(\frac{3}{2}, 0)}$, the key property of $H$ and $u$ that
explains this extended symmetry is that they are linear combinations of non-crossing diagrams,
i.e. diagrams in which lines do not cross. The non-crossing diagrams form an algebra which is
called the unoriented Jones--Temperley--Lieb algebra $uJTL_L(n)$. The $uJTL_L(n)$ algebra is
generated by the diagrams $e_i$ and the translation operator $u$:
\begin{align}
  \label{eq:9}
  u \quad = \quad
  \begin{tikzpicture}[scale=0.4]
    \foreach \i in {0, 1, 2, 5, 6, 7}{ \node[bullet] at (\i, 0) {}; \node[bullet] at (\i, 2)
      {}; } \node at (3.5, 1)
    {$\dots$}; \foreach \i in {0, 1, 5, 6}{ \draw (\i, 0) to[out=90, in=-90] (\i+1, 2); }
    \foreach \i in {2, 7}{ \draw (\i, 0) to[out=90, in=-130] (\i+0.5, 1); } \foreach \i in {0,
      5}{ \draw (\i-0.5, 1) to[out=50, in=-90] (\i, 2); }
  \end{tikzpicture} \quad.
\end{align}
Since we are considering a spin chain with periodic boundary conditions, the diagrams also have
a periodic boundary. These diagrams obey the relations:
\begin{align}
  \label{eq:10}
  e_i e_{i\pm1} e_i &= e_i \\
  e_i^2          &= n e_i \\
  u e_i          &= e_{i+1} u, \quad \forall i \\
  u^L            &= 1 \\
  e_1 u^2        &= e_1 e_2 \cdots e_{L-1} \quad .
\end{align}

\subsubsection{Extended \texorpdfstring{$O(n)$}{O(n)} symmetry}

Since $uJTL_L(n)$ is a subalgebra of the Brauer algebra $B_L(n)$, its elements commute with the
action of $O(n)$. However, the algebra of morphisms of $\mathcal{S}_L$ that commute with all elements of
$uJTL_L(n)$ is strictly larger than the span of the action of $O(n)$.

Let us exhibit a simple example of a morphism $g: \mathcal{S}_L \to \mathcal{S}_L$ that does not belong to the span of the
action of $O(n)$ but satisfies $[g, uJTL_L(n)] = 0$. Choose $g_1, g_2 \in \mathfrak{o}(n)$ such that
$g_1g_2 = 0$, and define the morphism
\begin{align}
\label{eq:13}
g: | \sigma_1 \rangle \otimes \dots \otimes | \sigma_L \rangle \mapsto \sum_{i = 1}^L \sum_{j = 1}^L | \sigma_1 \rangle \otimes \dots \otimes g_1
  | \sigma_i \rangle \otimes \dots \otimes g_2 | \sigma_j \rangle \otimes \dots \otimes | \sigma_L \rangle \ .
\end{align}
It is manifest that $[g, u] = 0$, and it is a simple exercise to show that $[g, e_1] = 0$, and
hence that $g$ commutes with the entire algebra $uJTL_L(n)$. The condition $g_1g_2 = 0$ ensures
that any contraction of two indices in the tensor ${(g_1)^a}_b {(g_2)^c}_d$ vanishes.

More generally, the algebra of morphisms that commute with $uJTL_L(n)$ is called the Read-Saleur
algebra $\mathcal{O}_L(n)$ \cite{rs07}. It contains all morphisms $g$ whose action is given by
\begin{align}
\label{eq:77}
g: | \sigma_1 \rangle \otimes \dots \otimes | \sigma_L \rangle \mapsto \sum_{i_1, \dots, i_k=1}^L | \sigma_1 \rangle \otimes \dots \otimes g_1 | \sigma_{i_1} \rangle \otimes \dots
  \otimes g_k | \sigma_{i_k} \rangle \otimes \dots \otimes | \sigma_L \rangle \ ,
\end{align}
where $g_1, \dots, g_k \in \mathfrak{o}(n)$ are such that any contraction of two of their indices vanishes. A
set of generators for this algebra can be obtained by acting on all tensors ${(g_1)^{a_1}}_{b_1}
\dots {(g_k)^{a_k}}_{b_k}$ with the periodic Jones--Wenzl projectors introduced in \eqref{eq:17},
see \cite{rs07} for more details.

According to Schur--Weyl duality, provided $n$ is large enough $\mathcal{S}_L$ admits the decomposition:
\begin{align}
\label{eq:11}
\mathcal{S}_L = \bigoplus_{r = \left\{\frac{L}{2}\right\}}^{\left\lfloor \frac{L}{2} \right\rfloor} \bigoplus_{s \in \frac{1}{r} \mathbb{Z} \cap
  (-1, 1]} \mathcal{W}^{(L)}_{(r, s)} \otimes \Lambda_{(r, s)} \ ,
\end{align}
where $\mathcal{W}^{(L)}_{(r, s)}$ are the irreducible modules of $uJTL_L(n)$, and
$\Lambda_{(r, s)}$ are the irreducible representations of $\mathcal{O}_L(n)$. Crucially, the representations
$\Lambda_{(r, s)}$ do not depend on $L$ provided $n$ is sufficiently large, see \cite{jrs22} for a
discussion. A new result of the present work is the understanding that the structure of the
representations $\Lambda_{(r, s)}$ can be deduced from the knowledge of the representation theory of
$uJTL_L(n)$, thanks to the projectors defined in \eqref{eq:17}.

\subsubsection{Dilute spin chain}

For many purposes it is useful to consider the following variant of the spin chain of
\eqref{eq:2}:
\begin{align}
\label{eq:78}
\mathcal{S}_L^{\text{dilute}} = ( [ \, ] \oplus [1] )^{\otimes L} \ .
\end{align}
In this spin chain, sites can either be empty, corresponding to $[\,]$, or carry an index in
$[1]$. Its continuum limit is described by the same $O(n)$ loop model CFT as the dense version,
with $\beta^2 \in [1, \tfrac{3}{2}]$, while $\beta^2 \in [\tfrac{1}{2}, 1]$ for the dense chain. In the dilute spin-chain, the
morphisms are represented by diagrams which can have empty sites, for instance
\begin{align}
  \begin{tikzpicture}[scale=0.4]
    \foreach \i in {1, ..., 3} {
      \node[bullet] at (\i, 0) {};
    }
    \foreach \i in {0, ..., 4} {
      \node[bullet] at (\i, 2) {};
    }
    \draw (1, 0) to[out=90, in=-90] (4, 2);
    \draw (0, 2) to[out=-90,in=-90] (2, 2);
  \end{tikzpicture} \ .
\end{align}
Denoting $\mathcal{V}^{(L)}_{(r, s)}$ the standard modules of the dilute algebra, the Schur--Weyl decomposition
in the dilute case is:
\begin{align}
\label{eq:72}
\mathcal{S}_L = \bigoplus_{r = 0}^{\left\lfloor \frac{L}{2} \right\rfloor} \bigoplus_{s \in \frac{1}{r} \mathbb{Z} \cap (-1, 1]} \mathcal{V}_{(r, s)}^{(L)} \otimes
  \Lambda_{(r, s)} \ .
\end{align}
In particular, the global symmetry of the dilute and dense models is the same.

\subsection{Symmetry at \texorpdfstring{$n \notin \mathbb{N}$}{n not integer}}
\label{subsec:nnotinN}

So far in this section, we have focused on the case of integer $n$. However, it is known that
the $O(n)$ spin chain for $n \in \mathbb{N}$ only has a non-trivial critical point when
$n \in \{1, 2\}$. Instead, the $O(n)$ loop model is well-defined for all values of $n$, and
critical in a certain domain $\mathcal{D}$ of the complex plane, with
$\mathcal{D} \cap \mathbb{R} = [-2, 2]$, see \cite[(5.22)]{rib24}. We thus need to generalise the definition of the
spin chain \eqref{eq:2} to the case of general $n$. The most natural language for this
generalisation is the language of categories.

\subsubsection{The Deligne category \texorpdfstring{$\RepOn$}{Rep O(n)}}

As was understood in \cite{br19}, the space of states of \eqref{eq:2} must be understood as an
object in the Deligne category $\RepOn$. The idea behind this construction is that the Brauer
algebra, i.e. the commutant of $O(n)$ when $n \in \mathbb{N}$, is well-defined for any $n$. Moreover, in
the decomposition \eqref{eq:8} obtained from Schur--Weyl duality, the Hamiltonian only acts
inside of the modules $B_{\lambda}^{(L)}$, so the vector space structure of the $O(n)$ representation
$\lambda$ is not needed to define the Hamiltonian operator. The idea of the Deligne construction is
thus to replace the vector space $[1] = \mathbb{R}^n$ by a formal object still denoted $[1]$. In order to
make sense of the decomposition \eqref{eq:8}, it remains to define two notions:
\begin{itemize}
\item The tensor products of objects;
\item Simple objects, corresponding when $n \in \mathbb{N}$ to irreducible representations of $O(n)$.
\end{itemize}
We refer the reader to \cite{br19} for details. In summary, the construction is done in two
steps:
\begin{itemize}
\item Consider first the category $\hatRepOn$, whose objects are the $[1]^{\otimes L}$, and whose
  morphisms $[1]^{\otimes L} \to [1]^{\otimes L'}$ are the Brauer diagrams. This category has a natural notion
  of tensor product: for objects, define
  $[1]^{\otimes L} \otimes [1]^{\otimes L'} = [1]^{\otimes L+L'}$, and for morphisms, for two diagrams
  $d_1, d_2$ define $d_1 \otimes d_2$ by drawing the two diagrams next to each other.
\item This category lacks a notion of simple object. Deligne's idea is to construct them as the
  images of the simple idempotent morphisms of $\hatRepOn$, a construction known as idempotent
  completion or Karoubi envelope. A simple idempotent morphism is a
  morphism $P$ such that $P^2 = P$, and such that there exist no non-trivial orthogonal
  idempotents $P_1, P_2$ with $P_1P_2 = P_2 P_1 = 0$ and $P = P_1 + P_2$. For instance, the
  following morphism is the simple idempotent which corresponds to the irreducible
  representation $[2]$ of $O(n)$ (symmetric traceless tensors) \cite[(5.13)]{br19}:
  \begin{align}
  \label{eq:15}
    P_{[2]} =
    \frac{1}{2} \left( \ 
    \begin{tikzpicture}[scale=0.4]
      \foreach \i in {0, 1} {
        \foreach \j in {0, 2} {
          \node[bullet] at (\i, \j) {};
        }
      } 
      \draw (0, 0) to[out=90, in=-90] (0, 2);
      \draw (1, 0) to[out=90, in=-90] (1, 2);
    \end{tikzpicture}
    +
     \begin{tikzpicture}[scale=0.4]
      \foreach \i in {0, 1} {
        \foreach \j in {0, 2} {
          \node[bullet] at (\i, \j) {};
        }
      } 
      \draw (0, 0) to[out=90, in=-90] (1, 2);
      \draw (1, 0) to[out=90, in=-90] (0, 2);
    \end{tikzpicture} \ \right)
    - \frac{1}{n}  \begin{tikzpicture}[scale=0.4]
      \foreach \i in {0, 1} {
        \foreach \j in {0, 2} {
          \node[bullet] at (\i, \j) {};
        }
      } 
      \draw (0, 0) to[out=90, in=90  , looseness=2] (1, 0);
      \draw (0, 2) to[out=-90, in=-90, looseness=2] (1, 2);
    \end{tikzpicture}
  \end{align}
  In general, it can be shown that the simple idempotents of the category $\hatRepOn$ are
  characterized by the conditions
  \begin{subequations}
      \label{eq:16}
    \begin{align}
      e_i P_{\lambda} &= 0, \quad i = 1, \dots, |\lambda| - 1 \\
      p P_{\lambda} &= \rho_{\lambda}(p) P_{\lambda}, \quad \forall p \in S_{|\lambda|}
    \end{align}
  \end{subequations}
  Here $p$ is any permutation diagram, i.e. any diagram with only through-lines, $|\lambda|$ is the
  number of boxes of the Young diagram $\lambda$, and $\rho_{\lambda}(p)$ denotes the action of the permutation
  $p$ in the irreducible module of the symmetric group $S_{|\lambda|}$ corresponding to the Young
  tableau $\lambda$.
\end{itemize}
In summary, irreducible representations of $O(n)$, which is the commutant of the Brauer algebra
$B_L(n)$, are characterized as the images of simple idempotent morphisms of the category
$\hatRepOn$. The decomposition \eqref{eq:8} becomes, as a decomposition of objects in the
category $\RepOn$:
\begin{align}
\label{eq:19}
\mathcal{S}_L \underset{B_L(n) \times O(n)}= \bigoplus_{r = \left\{ \frac{L}{2} \right\}}^{\frac{L}{2}} \bigoplus_{\lambda \vdash 2r} B^{(L)}_{\lambda} \otimes \lambda \ .
\end{align}
where $\lambda$ is the simple object in $\RepOn$ associated to the Young tableau $\lambda$.

\subsubsection{Category of modules of \texorpdfstring{$\mathcal{O}_{\bullet}(n)$}{the Read--Saleur algebras}}

The advantage of the categorical formulation is that it can be generalised to the $uJTL_L(n)$
algebra:
\begin{itemize}
\item Consider first the category $\hatRepOdotn$, whose objects are the $[1]^{\otimes L}$,
  $L \in \mathbb{N}$, and whose morphisms $[1]^{\otimes L} \to [1]^{\otimes L'}$ are the non-crossing Brauer diagrams
  with a periodic boundary.

\item The irreducible representations $\Lambda_{(r, s)}$ of $\mathcal{O}_L(n)$ are obtained as the images of the
  simple idempotent morphisms of the category $\hatRepOdotn$, which are characterized by the
  relations
  \begin{subequations}
    \label{eq:17}
    \begin{align}
      \label{eq:eP0}
      e_i P_{2r}(z) &= 0, \quad i = 1, \dots, 2r \\
      \label{eq:uPzP}
      u   P_{2r}(z) &= z P_{2r}(z) \ ,
    \end{align}
  \end{subequations}
  where $z^{2r} = 1$. These relations are the equivalent of \eqref{eq:16}, except we replaced
  the symmetric group $S_{|\lambda|}$ with the cyclic group, and we denoted the number of sites as
  $2r$ instead of $|\lambda|$.
\end{itemize}

By analogy with the case of the non-periodic Temperley--Lieb algebra, we call the simple
idempotent morphisms $P_{2r}(z)$ periodic Jones--Wenzl projectors. Obtaining explicit expressions
for these projectors is difficult, however it is possible that the recursion formulas from
\cite{Langlois_R_millard_2026} can be applied or adapted in order to efficiently compute the
projectors $P_{2r}(z)$. For the purposes of the present paper, we will only use the expressions
\eqref{eq:18} for the projectors up to $r = 2$, which can manually be checked to obey
\eqref{eq:17}. Here, $w$ denotes the weight of non-contractible loops winding around the
cylinder, e.g. for $L=2$
\begin{align}
\label{eq:73}
e_1e_2 \quad = \quad \begin{tikzpicture}[scale=0.4]
  \foreach \i in {1, 2}{
    \node[bullet] at (\i, 0) {};
    \node[bullet] at (\i, 2) {};
    \node[bullet] at (\i, 4) {};
  }
  \draw (1, 0) to[out=90, in=90, looseness=2] (2, 0);
  \draw (1, 2) to[out=-90,in=-90,looseness=2] (2, 2);
  \draw (1, 2) to[out=90, in=0] (0.5, 2.5);
  \draw (2, 2) to[out=90, in=180] (2.5, 2.5);
  \draw (1, 4) to[out=-90, in=0] (0.5, 3.5);
  \draw (2, 4) to[out=-90, in=180] (2.5, 3.5);
\end{tikzpicture} \quad =
 w \  \begin{tikzpicture}[scale=0.4]
  \foreach \i in {1, 2}{
    \node[bullet] at (\i, 0) {};
    \node[bullet] at (\i, 2) {};
  }
  \draw (1, 0) to[out=90, in=90, looseness=2] (2, 0);
  \draw (1, 2) to[out=-90, in=0] (0.5, 1.5);
  \draw (2, 2) to[out=-90, in=180] (2.5, 1.5);
\end{tikzpicture} \quad = \quad wue_1 \ .
\end{align}
\begin{subequations}
  \label{eq:18}
  \begin{align}
    P_1(z) =& 1 \ , \\
    P_2(z) =& \frac{1}{2}(1 + zu) \left\{1 - \frac{1}{n + z w}(e_1 + e_2) \right \} \ , \\
    P_3(z) =& \frac{1}{3}(1 + z^{-1}u + z^{-2}u^2) \left\{ 1 - \frac{1}{n + z + z^2}(e_1 + e_2 + e_3)
          \right\} \ ,\\
    \label{eq:P4}
    \begin{split}
      P_4(z) =& \frac{1}{4}\left(\sum_{k=0}^3 z^{-k}u^k \right) \bigg\{ 1 - \sum_{i=1}^4 \frac{n}{n^2 - 2(1+z^2)} e_i +
               \frac{1+z^2}{n^2 - 4} \sum_{i=1}^4 e_i e_{i+1}\bigg\}  \\
            & \qquad + \frac{1+z^2}{(n^2-4)(n^2 - 2 - zw)} R_4^{\dagger} R_4 \ ,
    \end{split}
  \end{align}
  where
  \begin{align}
  \label{eq:37}
    R_4 = \frac{1}{4} \sum_{i=1}^4 z^{-i}(2 C_iC_{i+2}e_{i+1} - n C_i C_{i+2}),
  \end{align}
  with $C_i$ as in \eqref{eq:6}. Here the $\dagger$ denotes the transpose with respect to the loop
  scalar product, obtained by reflecting the diagrams along the horizontal axis.
\end{subequations}

A crucial difference between $\RepOn$ and $\RepOdotn$ is that the latter does not admit a
natural tensor product structure compatible with its morphisms: diagrams in which a link crosses
the boundary do not remain non-crossing if we draw them next to each other: for instance, if $u$
is the translation operator on two sites, as Brauer diagrams
\begin{align}
\label{eq:20}
  u \otimes u =
  \begin{tikzpicture}[scale=0.4]
    \foreach \i in {1, 2, 3, 4} {
      \node[bullet] at (\i, 0) {};
      \node[bullet] at (\i, 2) {};
    }
    \draw (1, 0) to[out=90,in=-90] (2, 2);
    \draw (3, 0) to[out=90,in=-90] (4, 2);
    \draw (2, 0) to[out=90,in=-90] (1, 2);
    \draw (4, 0) to[out=90,in=-90] (3, 2);
  \end{tikzpicture} \ ,
\end{align}
which cannot be written as a $uJTL_L(n)$ diagram. As we will see in section \ref{sec:correls},
the notion of tensor product is replaced by the notion of fusion product, as defined in
\cite{im25}.

The decomposition \eqref{eq:11} is valid in the category $\RepOdotn$ for any generic $n$.

\subsection{CFT spectrum}
\label{subsec:cft_spec}

As $L \to \infty$, the spectrum of eigenvalues $E, e^{\frac{2 \pi P}{L}}$ of $H$ and $u$ is related to the spectrum of
eigenvalues $(\Delta, \bar\Delta)$ of the continuum operators $L_0, \bar L_0$ by the
relations\footnote{The relations below must sometimes be  corrected by finite (macroscopic)
  values of the momentum. These play for instance an important role in the study of anomalies.}
\cite{CARDY1986186}
\begin{align}
\label{eq:31}
E - E_0 &= \frac{2\pi}{L}(\Delta + \bar\Delta) \\
P &= (\Delta - \bar \Delta) \ ,
\end{align}
where $E_0$ is the energy of the ground state of $H$.

Comparing the decomposition \eqref{eq:11} to the torus partition function \eqref{eq:1} thus
shows that the spectrum of $H$ and $u$ on $\mathcal{W}^{(L)}_{(r, s)}$ converges to the spectrum of
$L_0 + \bar L_0 - \frac{c}{12}$ and $L_0 - \bar L_0$ on the conformal module
\begin{align}
\label{eq:32}
\mathcal{W}_{(r, s)} = \bigoplus_{n \in \mathbb{Z}} \mathcal{C}_{(r, s + 2n)} \ .
\end{align}
Thus, the spectrum of the loop model CFT is
\begin{align}
\label{eq:33}
\mathcal{S} = \bigoplus_{(r, s)} \mathcal{W}_{(r, s)} \otimes \Lambda_{(r, s)} \ .
\end{align}
This spectrum is an infinite direct sum of simple objects $\Lambda_{(r, s)}$ in $\RepOdotn$. As we
argued below \eqref{eq:34}, this decomposition means that we should think of conformal states as
carrying irreducible representations $\Lambda_{(r, s)}$ of the global symmetry, or equivalently as
morphisms $\Lambda_{(r, s)} \to \mathcal{W}_{(r, s)}$.  

\subsubsection{Diagonal fields}

We can define a variant of the loop model in which non-contractible loops are given an arbitrary
weight $w$, instead of the weight $n$. The technique used in \cite{fsz87} to compute the torus
partition function \eqref{eq:1} can be used to compute the partition function in this case. The
result is \cite[(2.137d)]{pr_thesis}:
\begin{align}
\label{eq:75}
Z(\tau, w) = \sum_{r \in \frac{1}{2} \mathbb{N}}  \sum_{s \in \frac{1}{r} \mathbb{Z}} \chi_{(r, s)}(\tau) g^0_{(r, s)}(w) \ ,
\end{align} 
where in the term $r=0$, the sum is over $s \in s_0 + 2 \mathbb{Z}$, where $s_0$ is such that $w = 2\cos(\pi
s_0)$. We interpret this result by saying that trading the degenerate family $\mathcal{W}_{(0, 2m+1 - \beta^2)}$
for a generic family of diagonal modules $\mathcal{W}_{(0, s \notin \mathbb{N}^{*} - \beta^2)}$ changes the weight of
non-contractible loops from $n = 2\cos(\pi(2m+1 - \beta^2))$ to $w = 2\cos(\pi s)$. In terms of the
$O(n)$ spin chain, the interpretation of this fact remains unclear.

\section{Correlation functions of the $O(n)$ model}
\label{sec:correls}

We now understand the structure of the space of states of loop models when $n$ is generic:
states are organised into interchiral modules $\mathcal{W}_{(r, s)}$, and states in the module
$\mathcal{W}_{(r, s)}$ transform under the representation $\Lambda_{(r, s)}$ of the extended global
symmetry. The representations $\Lambda_{(r, s)}$ are characterized as the images of the projectors
$P_{2r}(e^{i \pi s})$ defined by the relations \eqref{eq:17}. These relations state that the
tensors in $\Lambda_{(r, s)}$ are completely traceless, and transform according to an irreducible
representation of the group of cyclic permutations acting on their indices.

\subsection{Decomposition of Riemann surfaces and fusion product}

The key result of the present paper is an algebraic characterization of the factors
$g^M_{(r, s)}(n)$. We express them algebraically in terms of the periodic Jones--Wenzl projectors
in \eqref{eq:57}, \eqref{eq:58}. For concreteness, we focus on sphere four-point functions, but
our method can be generalised to $N$-point functions on any Riemann surface, see \eqref{eq:81}.

\subsubsection{Correlation functions in the Hamiltonian formalism}

In section \ref{sec:spec}, we have studied the spectrum of the $O(n)$ spin chain on a circle. In
the CFT, we are interested in computing correlation functions of primary fields, which
correspond in the lattice model to the leading eigenstates in the Temperley--Lieb modules $\mathcal{W}^{(L)}_{(r, s)}$.

A lattice geometry which is convenient in order to discretise correlation functions of primary fields, is
to insert each field at the end of a long cylinder attached to the surface. For instance, sphere
four-point functions can be obtained by taking the continuum limit of lattices with the
following shape:
\begin{align}
  \label{eq:38}
  \begin{tikzpicture}[scale=0.7]
    \draw (-2,1.2) circle (.2 and .5);
    \draw (-2,-1.2) circle (.2 and .5);
    \begin{scope}[shift={(2,1.2)}, xscale=.4]
      \draw (0,-.5) arc (-90:90:.5);
      \draw[dashed] (0,.5) arc (90:270:.5);
    \end{scope}
    \begin{scope}[shift={(2,-1.2)}, xscale=.4]
      \draw (0,-.5) arc (-90:90:.5);
      \draw[dashed] (0,.5) arc (90:270:.5);
    \end{scope}
    \draw[out=0, in=180] (-2,1.7) to (0,.9) to (2,1.7);
    \draw[out=0, in=180] (-2,-1.7) to (0,-.9) to (2,-1.7);
    \draw[out=0, in=0, looseness=2.5] (-2,-.7) to (-2,.7);
    \draw[out=180, in=180, looseness=2.5] (2,-.7) to (2,.7);
    \node[draw, cross out, inner sep=2pt] at (-2,1.2) {};
    \node[draw, cross out, inner sep=2pt] at (2,1.2) {};
    \node[draw, cross out, inner sep=2pt] at (2,-1.2) {};
    \node[draw, cross out, inner sep=2pt] at (-2,-1.2) {};
    \node[left] at (-2.4, 1.3) {$V_2$};
    \node[right] at (2.4, 1.3) {$V_3$};
    \node[right] at (2.4,-1.3) {$V_4$};
    \node[left] at (-2.4,-1.3) {$V_1$};
    \draw[-stealth] (-3, -2.3) to (3, -2.3) node[right] {$t$};
  \end{tikzpicture} \ .
\end{align}
In order to compute such a correlation function in an operator formalism, for instance with the
time flowing as in \eqref{eq:38}, we need an operation of fusion, which takes two states and
merges them into a single one.

\subsubsection{Fusion in the $O(n)$ loop model}

Recall from \eqref{eq:11} that states of the spin chain can be represented as morphisms
$\Lambda_{(r, s)} \to \mathcal{W}_{(r, s)}$. Thanks to this fact, we can define the fusion of states of the spin
chain using the notion of fusion introduced in \cite{im25}. Let us denote
$d_1 \times d_2 \in uJTL_{L_3}(n)$ the image of
$(d_1, d_2) \in uJTL_{L_1}(n) \times uJTL_{L_2}(n)$ under the bifunctor of \cite{im25}. The
diagrammatic rules \cite[eq. (1.4)]{im25} then imply that the lattice correlation function of
four arbitrary states on the surface pictured in \eqref{eq:38} is:
\begin{align}
\label{eq:40}
\left\langle V_1 V_2 V_3 V_4 \right\rangle = \left\langle  (T_{L_3}^{M_3}V_3) \times (T_{L_4}^{M_4} V_4) \middle| T_L^M \middle|
  (T_{L_1}^{M_1}V_1) \times (T_{L_2}^{M_2}V_2) \right\rangle \ .
\end{align}
Here, the scalar product is the scalar product of link patterns, i.e.\ the composition of
morphisms in $\RepOdotn$. We have denoted $L_i, M_i$ the circumferences and lengths measured in lattice
sites of each cylinder, and $L, M$ the circumference and length of the central cylindrical
piece. The operator $T_L$ is the transfer matrix of the loop model on a cylinder of
circumference $L$.

Note that this expression is valid in full generality. It does not require the model to be at
its critical point, or the states $V_i$ to be eigenvectors, and it is valid on a finite lattice.

\subsection{Combinatorial maps}
\label{subsec:cmaps}

Because the states $V_i$ can be seen as morphisms $\Lambda_{(r_i, s_i)} \to \mathcal{W}_{(r, s)}$, the fusion
defined in \cite{im25} defines a fusion for the objects $\Lambda_{(r, s)}$. The statement that
correlation functions are invariant under the global symmetry then becomes, for a general
$N$-point function on the sphere:
\begin{align}
\label{eq:39}
  \left\langle \prod_{i=1}^N V_{(r_i, s_i)} \right\rangle \in \operatorname{Hom}(\underset{i=1}{\overset{N}{\times}} \Lambda_{(r_i, s_i)}, 1) \ .
\end{align}
Here, $\operatorname{Hom}(\times_{i=1}^N \Lambda_{(r_i, s_i)}, 1)$ denotes the space of morphisms from the
fusion product $\times_{i=1}^N \Lambda_{(r_i, s_i)}$ to the trivial representation. A basis for this space
is formed by the set of $N$-point combinatorial maps on the sphere, which we denote
$\mathcal{M}_{0, N}(r_1, \dots, r_N)$ \cite{gjnrs23}. They are defined as graphs with $N$ vertices of
valency $2r_1, \dots, 2 r_N$, embedded in the Riemann sphere.  Because of the relation
\eqref{eq:eP0}, we exclude monogons, i.e. faces bounded by a single edge, and because of
\eqref{eq:uPzP} the edges at a given vertex are considered up to cyclic permutations. We refer
the reader to \cite{gjnrs23} for detailed definitions. As an example, in
$\mathcal{M}_{0, 4}(\frac{1}{2}, \frac{1}{2}, \frac{1}{2}, \frac{1}{2})$ there are three combinatorial maps:
\begin{align}
  \label{eq:41}
  M_s \  = \  \begin{tikzpicture}[baseline=(base), scale = .4]
    \coordinate (base) at (0, 1);
    \draw (0, 0) node[bigbullet, inner sep = 0pt]{};
    \draw (3, 0) node[bigbullet, inner sep = 0pt]{};
    \draw (0, 3) node[bigbullet, inner sep = 0pt]{};
    \draw (3, 3) node[bigbullet, inner sep = 0pt]{};
    \node[left] at (0, 0) {$_1$};
    \node[left] at (0, 3) {$_2$};
    \node[right] at (3, 3) {$_3$};
    \node[right] at (3, 0) {$_4$};
    \draw[red] (0, 0) -- (0, 3);
    \draw[red] (3, 0) -- (3, 3);
  \end{tikzpicture}
  \qquad \qquad
  M_t \  = \  \begin{tikzpicture}[baseline=(base), scale = .4]
    \coordinate (base) at (0, 1);
    \draw (0, 0) node[bigbullet, inner sep = 0pt]{};
    \draw (3, 0) node[bigbullet, inner sep = 0pt]{};
    \draw (0, 3) node[bigbullet, inner sep = 0pt]{};
    \draw (3, 3) node[bigbullet, inner sep = 0pt]{};
    \node[left] at (0, 0) {$_1$};
    \node[left] at (0, 3) {$_2$};
    \node[right] at (3, 3) {$_3$};
    \node[right] at (3, 0) {$_4$};
    \draw[red] (0, 0) -- (3, 0);
    \draw[red] (0, 3) -- (3, 3);
  \end{tikzpicture}
  \qquad \qquad
  M_u \  = \  \begin{tikzpicture}[baseline=(base), scale = .4]
    \coordinate (base) at (0, 1);
    \draw (0, 0) node[bigbullet, inner sep = 0pt]{};
    \draw (3, 0) node[bigbullet, inner sep = 0pt]{};
    \draw (0, 3) node[bigbullet, inner sep = 0pt]{};
    \draw (3, 3) node[bigbullet, inner sep = 0pt]{};
    \node[left] at (0, 0) {$_1$};
    \node[left] at (0, 3) {$_2$};
    \node[right] at (3, 3) {$_3$};
    \node[right] at (3, 0) {$_4$};
    \draw[red] (3, 0) -- (0, 3);
    \draw[red] (0, 0) to [out = -30, in = -135] (3.5, -.5) to [out = 45, in = -60] (3, 3);
  \end{tikzpicture} \quad .
\end{align}

\subsection{Sphere three-point functions}
\label{subsec:3pt}

Because any Riemann surface can be constructed by gluing together pair-of-pants surfaces, the
correlation function on the pair-of-pants surface, i.e.\ the three-punctured sphere, is a
fundamental quantity in any CFT.

\subsubsection{Uniqueness}

In loop models, we have seen that in general correlation functions are vectors in a
multi-dimensional space of morphisms \eqref{eq:39}, with a basis indexed by combinatorial
maps. In the particular case of sphere three-point functions, however,
\begin{align}
\label{eq:43}
  \dim \left[ \operatorname{Hom}(\times_{i=1}^3 \Lambda_{(r_i, s_i)}, 1) \right] = |\mathcal{M}_{0, 3}(2r_1, 2r_2, 2r_3)| =
  \begin{cases}
    1 & \text{ if } \sum r_i \in \mathbb{N} \\
    0 & \text{else} 
  \end{cases} \ .
\end{align}
This means that there is a unique three-point function for any three external fields, provided
the condition $\sum r_i \in \mathbb{N}$ is satisfied, so that the legs of the fields can all be contracted
together.

\subsubsection{Examples}
Below are a few examples of sphere three-point combinatorial maps, with the corresponding values
of $(2r_1, 2r_2, 2r_3)$:
\begin{align}
  \begin{tikzpicture}[baseline=(base), scale = .5]
    \coordinate (base) at (0, .8);
    \node[bigbullet, inner sep = 0] at (0, 0) (a) {};
    \node[bigbullet, inner sep = 0] at (3, 0) (c) {};
    \node[bigbullet, inner sep = 0] at (1.5, 2.6) (b) {};
    \draw (a) -- (c);
    \draw (b) -- (c);
    \draw (a) to [out = 75, in = -135] (b);
    \draw (a) to [out = 45, in = -105] (b);
    \node at (-4.5, -1.5) {$(2r_1, 2r_2, 2r_3)$:};
    \node at (1.5, -1.5) {$(3, 3, 2)$};
  \end{tikzpicture}
  \qquad \quad
  \begin{tikzpicture}[baseline=(base), scale = .5]
    \coordinate (base) at (0, .8);
    \node[bigbullet, inner sep = 0] at (0, 0) (a) {};
    \node[bigbullet, inner sep = 0] at (3, 0) (c) {};
    \node[bigbullet, inner sep = 0] at (1.5, 2.6) (b) {};
    \draw (a) -- (c);
    \draw (a) -- (b);
    \draw (a) to [out = -15, in = -90] (3.5, 0) to [out = 90, in = 15] (a);
    \node at (1.5, -1.5) {$(4, 1, 1)$};
  \end{tikzpicture}
  \qquad \quad
  \begin{tikzpicture}[baseline=(base), scale = .5]
    \coordinate (base) at (0, .8);
    \node[bigbullet, inner sep = 0] at (0, 0) (a) {};
    \node[bigbullet, inner sep = 0] at (3, 0) (c) {};
    \node[bigbullet, inner sep = 0] at (1.5, 2.6) (b) {};
    \draw (a) to [out = 75, in = -135] (b);
    \draw (a) to [out = 45, in = -105] (b);
    \draw (a) to [out = -15, in = -90] (3.5, 0) to [out = 90, in = 15] (a);
    \draw (a) to [out = -30, in = -90] (3.8, 0) to [out = 90, in = 30] (a);
    \node at (1.5, -1.5) {$(6, 2, 0)$};
  \end{tikzpicture}
\end{align}

\subsubsection{Structure constants}
The structure constants for three-point functions of loop models are known analytically
\cite{jnrr25}:
\begin{align}
  C_{123} =\prod_{\epsilon_1,\epsilon_2,\epsilon_3=\pm} \Gamma_\beta^{-1} \left(\tfrac{\beta+\beta^{-1}}{2} + \tfrac{\beta}{2}\left|\textstyle{\sum_i} \epsilon_ir_i\right| + \tfrac{\beta^{-1}}{2}\textstyle{\sum_i} \epsilon_is_i\right)\ .
  \label{cref}
\end{align}
Here $\Gamma_{\beta}$ is the Barnes double Gamma function, see \cite{rib24}. This result was checked
numerically by taking the continuum limit of the lattice three-point functions \cite{jnrr25}, and
proven rigorously within CLE for a few examples \cite{acsw21}.

\subsection{Four-point functions}

In order to obtain an expansion into conformal blocks as in \eqref{eq:36}, a standard procedure
(see \cite{eber23} for a review) is to insert a resolution of the identity on a circle
separating the four insertions into two groups of two. For instance the $s$-channel expansion is
obtained by inserting a resolution of the identity on the following circle:
\begin{align}
\label{eq:45}
  \begin{tikzpicture}[scale=0.7]
    \draw (-2,1.2) circle (.2 and .5);
    \draw (-2,-1.2) circle (.2 and .5);
    \begin{scope}[shift={(2,1.2)}, xscale=.4]
      \draw (0,-.5) arc (-90:90:.5);
      \draw[dashed] (0,.5) arc (90:270:.5);
    \end{scope}
    \begin{scope}[shift={(2,-1.2)}, xscale=.4]
      \draw (0,-.5) arc (-90:90:.5);
      \draw[dashed] (0,.5) arc (90:270:.5);
    \end{scope}
    \draw[out=0, in=180] (-2,1.7) to (0,.9) to (2,1.7);
    \draw[out=0, in=180] (-2,-1.7) to (0,-.9) to (2,-1.7);
    \draw[out=0, in=0, looseness=2.5] (-2,-.7) to (-2,.7);
    \draw[out=180, in=180, looseness=2.5] (2,-.7) to (2,.7);
    \node[draw, cross out, inner sep=2pt] at (-2,1.2) {};
    \node[draw, cross out, inner sep=2pt] at (2,1.2) {};
    \node[draw, cross out, inner sep=2pt] at (2,-1.2) {};
    \node[draw, cross out, inner sep=2pt] at (-2,-1.2) {};
    \node[left] at (-2.4, 1.3) {$V_2$};
    \node[right] at (2.4, 1.3) {$V_3$};
    \node[right] at (2.4,-1.3) {$V_4$};
    \node[left] at (-2.4,-1.3) {$V_1$};
    \begin{scope}[xscale=.4]
      \draw[very thick, blue] (0,-.9) arc (-90:90:.9);
      \draw[dashed, very thick, blue] (0,.9) arc (90:270:.9);
    \end{scope}
  \end{tikzpicture} \ .
\end{align}

\subsubsection{Resolution of the identity}

Let us first write the decomposition of the identity operator inside of one of the modules
$\mathcal{W}^{(L)}_{(r, s)}$. We denote
$\mathcal{B}^{(L)}_{(r, s)} = \{ | \mathcal{L} V_{(r, s)} \rangle \}$ an eigenbasis of the Hamiltonian operator
$H$ inside of $\mathcal{W}^{(L)}_{(r, s)}$, and $(G^{-1}_{\mathcal{L}, \mathcal{L}'})$ the coefficients of the inverse of the Gram
matrix of the Temperley--Lieb scalar product in this basis. Then
\begin{align}
\label{eq:47}
\operatorname{id}_{\mathcal{W}^{(L)}_{(r, s)}} = \sum_{\mathcal{L}, \mathcal{L}' \in \mathcal{B}^{(L)}_{(r, s)}} G^{-1}_{\mathcal{L}, \mathcal{L}'} | \mathcal{L}V_{(r, s)} \rangle \langle \mathcal{L}'
  V_{(r, s)} | \ .
\end{align}
We have argued in section \ref{subsec:cft_spec} that in the scaling limit as in \eqref{eq:31},
the spectrum of the Hamiltonian on $\mathcal{W}^{(L)}_{(r, s)}$ converges to the spectrum of the continuum
hamiltonian on $\mathcal{W}_{(r, s)}$ \eqref{eq:32}. We moreover conjecture that the matrix elements
$G^{-1}_{\mathcal{L}, \mathcal{L}'}$ converge in the scaling limit to the matrix elements of the inverse Shapovalov
form in the module $\mathcal{W}_{(r, s)}$:
\begin{align}
\label{eq:48}
  \lim_{\text{critical}} G^{-1}_{\mathcal{L}, \mathcal{L}'} = S^{-1}_{\mathcal{L}, \mathcal{L}'} \ ,
\end{align}
where, in the continuum, the basis $| \mathcal{L} V_{(r, s)} \rangle$ denotes the basis of the module $\mathcal{W}_{(r, s)}$
obtained as the limit of the bases in finite size.
We can now write the identity operator of $\mathcal{S}_L$ as
\begin{align}
\label{eq:49}
\operatorname{id}_{\mathcal{S}_L} = \sum_{(r, s)} \sum_{\mathcal{L}, \mathcal{L}' \in \mathcal{B}^{(L)}_{(r, s)}} G^{-1}_{\mathcal{L}, \mathcal{L}'} | \mathcal{L} V_{(r, s)} \rangle \circ P_{2r}(e^{i \pi s}) \circ \langle
  \mathcal{L}' V_{(r, s)} | \ .
\end{align}
Here we again see states $| \mathcal{L} V_{(r, s)} \rangle$ as morphisms $\Lambda_{(r, s)} \to \mathcal{W}^{(L)}_{(r, s)}$, so that
the composition of morphisms in \eqref{eq:49} makes sense.

\subsubsection{Factorisation of combinatorial maps}

The resolution of the identity \eqref{eq:49} can be inserted into the expression \eqref{eq:40}
for the sphere four-point correlation function. We obtain:
\begin{multline}
\label{eq:50}
  \left\langle V_1 V_2 V_3 V_4 \right\rangle = \sum_{(r, s)} \sum_{\mathcal{L}, \mathcal{L}' \in \mathcal{B}_{(r, s)}} G_{\mathcal{L}, \mathcal{L}'}^{-1}
  \left\langle  (T_{L_3}^{M_3}V_3) \times (T_{L_4}^{M_4} V_4) \middle| T_L^M \middle| \mathcal{L} V_{(r, s)} \right\rangle
  \circ P_{2r}(e^{i \pi s}) \\
 \quad \circ \left\langle \mathcal{L}' V_{(r, s)} \middle| (T_{L_1}^{M_1}V_1) \times (T_{L_2}^{M_2}V_2)\right\rangle \ .
\end{multline}
Let us represent this object diagrammatically. The last bracket of \eqref{eq:50} is a
composition of morphisms
$\Lambda_{(r_1, s_1)} \times \Lambda_{(r_2, s_2)} \to \mathcal{W}^{(L_1)}_{(r_1, s_1)} \times \mathcal{W}^{(L_2)}_{(r_2, s_2)} \to
\mathcal{W}^{(L)}_{(r, s)} \to \Lambda_{(r, s)}$. The numerical results of \cite{jnrr25} can be interpreted as the
conjecture that, if $| V_{(r, s)} \rangle, | V_1 \rangle, | V_2 \rangle$ are leading eigenstates in
$\mathcal{W}^{(L)}_{(r, s)}$, $\mathcal{W}^{(L)}_{(r_1, s_1)}$, $\mathcal{W}^{(L)}_{(r_2, s_2)}$,
\begin{align}
\label{eq:51}
\left\langle V_{(r, s)} \middle| (T_{L_1}^{M_1}V_1) \times (T_{L_2}^{M_2}V_2)\right\rangle = \left\langle V_{(r, s)}
  V_1 V_2 \right\rangle P^{\Lambda_{(r_1, s_1)} \times \Lambda_{(r_2, s_2)}}_{\Lambda_{(r, s)}} \ ,
\end{align}
where $P^{\Lambda_{(r_1, s_1)} \times \Lambda_{(r_2, s_2)}}_{\Lambda_{(r, s)}}$ is the projector
$\Lambda_{(r_1, s_1)} \times \Lambda_{(r_2, s_2)} \to \Lambda_{(r, s)}$, and the correlation function on the right is the
sphere three-point function of the CFT. This projector is unique because
\begin{align}
\label{eq:52}
  \dim \operatorname{Hom}(\Lambda_{(r_1, s_1)} \times \Lambda_{(r_2, s_2)} \to \Lambda_{(r, s)})
  &= \dim
    \operatorname{Hom} \left( \Lambda_{(r_1, s_1)} \times \Lambda_{(r_2, s_2)} \times \Lambda_{(r, s)}, 1 \right) \nonumber\\
  &= |\mathcal{M}_{0, 3}(r_1, r_2, r)| = 1
\end{align}
as discussed in \eqref{eq:43}. We further conjecture that more generally, for any state $| \mathcal{L}'
V_{(r, s)} \rangle$ in $\mathcal{W}_{(r, s)}$, the scalar products in \eqref{eq:50} converge to the CFT
three-point functions:
\begin{align}
\label{eq:53}
  \lim_{\text{critical}} \left\langle \mathcal{L}' V_{(r, s)} \middle| V_1 \times V_2 \right\rangle = \left\langle \mathcal{L}' V_{(r, s)} V_1 V_2 \right\rangle \ .
\end{align}
By taking the critical limit of \eqref{eq:50}, we thus obtain the conformal block decomposition
of \eqref{eq:36}, where
$g_{(r, s)} \in \operatorname{Hom} \left( \Lambda_{(r_1, s_1)} \times \Lambda_{(r_2, s_2)}, \Lambda_{(r_3, s_3)} \times \Lambda_{(r_4,
  s_4)} \right)$ are given by
\begin{align}
\label{eq:57}
g_{(r, s)} = (P_{\Lambda_{(r, s)}}^{\Lambda_{(r_3, s_3)} \times \Lambda_{(r_4, s_4)}})^{\dagger} \circ P_{2r}(e^{i \pi s}) \circ
  P^{\Lambda_{(r_1, s_1)} \times \Lambda_{(r_2, s_2)}}_{\Lambda_{(r, s)}} \ .
\end{align}
Here $\dagger$ is the transpose with respect to the bilinear form $\left\langle \cdot | \cdot \right\rangle$.
Diagrammatically, the morphisms $g_{(r, s)}$ are represented as
\begin{align}
\label{eq:58}
  g_{(r, s)} \  = \  \begin{tikzpicture}[scale=0.4]
    \node[bullet] at (0, -0.5) {};
    \node[bullet] at (0,  3.5) {};
    \node[bullet] at (3,  1.5) {};
    \node[bullet] at (9, -0.5) {};
    \node[bullet] at (9,  3.5) {};
    \node[bullet] at (6,  1.5) {};
    \draw (3, 0) rectangle (6, 3); \node at (4.5, 1.5) {$_{P_{2r}(e^{i \pi s})}$};
    \draw[thick, red] (0, -0.5) to[out=0, in=200] (3, 1.5);
    \draw[thick, red] (3, 1.5) to[out=235, in=0] (0, -1) to[out=180, in=200, looseness=2] (0, 0)
    to[out=20, in=180] (3, 1.5);
    \draw[thick, red] (3, 1.5) to[out=160, in=0] (0, 3.5);
    \draw[thick, red] (6, 1.5) to[out=-45, in=180] (9, -0.5);
    \draw[thick, red] (6, 1.5) to[out=-22.5, in=90] (9, -0.5);
    \draw[thick, red] (6, 1.5) to[out=45, in=180]   (9, 3.5);
    \draw[thick, red] (6, 1.5) to[out=22.5, in=-90] (9, 3.5);
  \end{tikzpicture}
\end{align}
For the purpose of drawing this example we have chosen $r=2$,
$(r_1, r_2, r_3, r_4) = (\frac{1}{2}, \frac{1}{2}, 1, 1)$. The components $g_{(r, s)}^M$ of the morphisms
$g_{(r, s)}(n)$ in the basis of combinatorial maps are obtained by expanding $P_{2r}$ in the
basis of Temperley--Lieb diagrams \eqref{eq:18}. The coefficients of this expansion are rational
functions of the loop weights $n, w_i, i=1,\dots, 4$ and $w_x$, $x \in \{s, t, u\}$ defined at the
beginning of section \eqref{subsec:VPs}. Moreover, for a Temperley--Lieb diagram $d$,
$P^{\Lambda_3 \times \Lambda_4}_{\Lambda_{(r, s)}} \circ d \circ P^{\Lambda_1 \times \Lambda_2}_{\Lambda_{(r, s)}}$ is polynomial in the loop
weights. This shows that $g_{(r, s)}$ is a rational function in the loop weights, as observed in
numerical bootstrap computations.

\subsubsection{Role of the extended symmetry}

It is worth pausing here to emphasize the role of the extended symmetry. The $O(n)$ symmetry
constrains the representations appearing when two spin operators $V_{(\frac12,0)}$ act on the
vacuum to be $\{[\,],[2],[1^2]\}$.  This means that in a theory with only this symmetry, there
would be only three fusion channels: each channel $\lambda$ in turn would contain an infinity of
primary fields with the same $O(n)$ symmetry, obtained as critical limits of the states in the
Brauer module $B_{\lambda}$ (models of this type have been studied e.g. in \cite{CANDU2009487}). What
happens in our case is different. The $O(n)$ generators acting on the labels $a,b$ of
$V_{(\frac{1}{2},0)}^aV_{(\frac{1}{2},0)}^b|0\rangle$ as usual can only generate states in
$\{[\,],[2],[11]\}$ ($|0\rangle$ being a singlet does not play any role from the $O(n)$ point of
view). However, the vacuum is (this is clear when we consider it as arising from the scaling
limit of the lattice model ground-state) a complicated combination of link patterns, many of
these containing arches whose ends are separated by the points of insertion of the
$V_{(\frac{1}{2},0)}$. For instance if $L=4$ and the spins are inserted at sites $i=2, 4$:
\begin{align}
  \label{eq:44}
  V_{(\frac{1}{2}, 0)}(i = 2) V_{(\frac{1}{2}, 0)}(i = 4) \big| \ 
  \begin{tikzpicture}[scale=0.4, baseline=-0.15cm]
    \foreach \i in {0, ..., 3}{
      \node[bullet] at (\i, 0) {};
    }
    \draw (0, 0) to[out=-90, in=-90] (2, 0);
  \end{tikzpicture} \  \big\rangle \quad = \quad
  \begin{tikzpicture}[scale=0.4, baseline=-0.15cm]
    \foreach \i in {0, ..., 3}{
      \node[bullet] at (\i, 0) {};
    }
    \draw (0, 0) to[out=-90, in=-90, looseness=2.5] (2, 0);
    \node[draw, cross out, inner sep=2pt] at (1,-1) {};
    \node[draw, cross out, inner sep=2pt] at (3,-1) {};
    \draw (1, 0) to (1, -1);
    \draw (3, 0) to (3, -1);
  \end{tikzpicture} \  .
\end{align}
In \eqref{eq:44} we have represented a state of the dilute spin chain, in which sites can either
be empty or carry a strand of loop. In terms of colors ($O(n)$ labels in $[1]$), the right-hand
side of \eqref{eq:44} is the state $\sum_c |cacb\rangle$. As $L \to \infty$, acting with two copies of
$V_{(\frac{1}{2}, 0)}$ on the vacuum produces states with any number of arches separated by the
insertions:
\begin{align}
\label{eq:46}
\begin{tikzpicture}[scale=0.4]
    \foreach \i in {0, 1, 2, 4, 5}{
      \node[bullet] at (\i, 0) {};
    }
    \node[bullet] at (-2, 0) {};
    \node at (-1, 0) {$\dots$};
    \node at (3, 0)  {$\dots$};
    \draw (0, 0) to[out=-90, in=180] (1, -2.5);
    \draw (1, -2.5) to[out=0,in=-90] (2, 0);
    \draw (-2, 0) to[out=-90, in=180] (1, -3);
    \draw (1, -3) to[out=0, in=-90] (4, 0);
    \draw (1, 0) to (1, -2) node[draw, cross out, inner sep=2pt] {};
    \draw (5, 0) to (5, -2) node[draw, cross out, inner sep=2pt] {};
\end{tikzpicture} \quad .
\end{align}
This state is a morphism
$\Lambda_{(\frac{1}{2}, 0)} \times \Lambda_{(\frac{1}{2}, 0)} \to \bigoplus_s \Lambda_{(r, s)}$, where
$r-1$ is the number of arches.  The point is now that, while the $O(n)$ generators act on these
states as if the extra contractions were absent, the generators of the extended algebra (which
act simultaneously on multiple sites) do not \cite{rs07}: rather, they couple to the
representations $\Lambda_{(r, s)}$, where $r-1$ is the number of separating arches. Hence, from the
point of view of the extended symmetry, acting with the two $V_{(\frac{1}{2},0)}$ on the ground state
couples to an infinity of modules --- all the $\Lambda_{(r,s)}$ with $r\geq 1$.\footnote{One can check that
  each of these modules contains a copy of the $O(n)$ representations $[2],[11],[\,]$.} In
physical terms, we can say that the insertions of $V_{(\frac{1}{2},0)}$ ``catch'' loops which spontaneously
appear and disappear in the fluctuating vacuum.\footnote{We emphasize this would not happen in a
  model with only $O(n)$ symmetry: in this case, all states in \eqref{eq:46} would belong to the
  same two-leg module of the Brauer algebra, and not couple to higher representations. The loops
  would not be ``trapped'' because crossings would be allowed.}

These trapped loops, along with the loop strands emanating from the field insertions, carry
degrees of freedom. Applying the periodic Jones--Wenzl projector $P_{2r}(e^{i \pi s})$ to these
degrees of freedom isolates the component transforming in the representation $\Lambda_{(r, s)}$ of the
extended $O(n)$ symmetry. This explains why the amplitude of the block $\mathcal{G}_{(r, s)}$ contains
the factor $g_{(r, s)}^M$ of \eqref{eq:57}:

To evaluate the four-point function of $V_{(\frac{1}{2},0)}$ fields, the conjugate vacuum has to be
inserted, at a later imaginary times in the setup of the \eqref{eq:46}. This can trap loops,
which are forced to propagate until the conjugate vacuum is inserted. In the example shown in
\eqref{eq:84}, these loops surround one of the lines connecting two of the
$V_{(\frac{1}{2}, 0)}$:
\begin{align}
\label{eq:84}
  \begin{tikzpicture}[scale=0.4]
    \foreach \i in {0, ..., 3}{
      \node[bullet] at (\i, 0) {};
    }
    \draw (0, 0) to[out=-90, in=-90, looseness=2.5] (2, 0);
    \draw (0, 0) to[out=90,  in=90,  looseness=2.5] (2, 0);
    \node[draw, cross out, inner sep=2pt] at (1,-1) {};
    \node[draw, cross out, inner sep=2pt] at (1,1) {};
    \node[draw, cross out, inner sep=2pt] at (3,-1) {};
    \node[draw, cross out, inner sep=2pt] at (3,1) {};
    \draw (1, 0) to (1, -1);
    \draw (1, 0) to (1, 1);
    \draw (3, 0) to (3, -1);
    \draw (3, 0) to (3, 1);
\end{tikzpicture} \ .
\end{align}
The contribution from the degrees of freedom transforming in $\Lambda_{(r, s)}$ is then the
expectation value of the projector $P_{(r,s)}$, evaluated with the insertions.

Note that the ``trapped loops'' can be involved in some of the contractions as shown in the
following diagram, with $r_1=r_2 =1, r_3 = r_4 = \tfrac{1}{2}$, $r=3$, obtained in \eqref{eq:57} from the
term in $P_6(z)$ proportional to the identity diagram:
\begin{align}
\label{eq:35}
\begin{tikzpicture}[scale=0.4]
  \foreach \j in {1, ..., 6}{
    \node[bullet] at (0, \j) {};
    \node[bullet] at (2, \j) {};
    \draw (0, \j) -- (2, \j);
  }
  \node[draw, cross out=2pt] at (-1, 1.5) {};
  \node[draw, cross out=2pt] at (-1, 4.5) {};
  \node[draw, cross out=2pt] at (3, 5) {};
  \node[draw, cross out=2pt] at (3, 2) {};
  \draw (0, 6) to[out=180, in=180, looseness=2] (0, 3);
  \draw (2, 6) to[out=0, in=0, looseness=3] (2, 4);
  \draw (2, 1) to[out=0, in=0, looseness=3] (2, 3);
  \draw (-1, 1.5) to[out=-30, in=180] (0, 1);
  \draw (-1, 1.5) to[out=30, in=180] (0, 2);
  \draw (-1, 4.5) to[out=-30, in=180] (0, 4);
  \draw (-1, 4.5) to[out=30, in=180]  (0, 5);
  \draw (2, 2) to (3, 2);
  \draw (2, 5) to (3, 5);
\end{tikzpicture} = \begin{tikzpicture}[scale=0.5]
\node[draw, cross out=2pt] at (0, 0) {};
\node[draw, cross out=2pt] at (0, 2) {};
\node[draw, cross out=2pt] at (2, 0) {};
\node[draw, cross out=2pt] at (2, 2) {};
\draw (0, 0) to (0, 2);
\draw (0, 0) to (2, 0);
\draw (0, 2) to (2, 2);
\end{tikzpicture} \quad .
\end{align}
Note also that this phenomenon does not arise for two-point functions. Geometrically, a loop
cannot be trapped by a single operator insertion and can always be contracted around the
sphere\footnote{In the case of the $V_P$, loops surrounding one insertion are given a modified
  weight, but they are not forced to propagate.} --- something that has a close algebraic
translation in terms of $O(n)$ labels.

\section{Examples}
\label{sec:examples}

We now give several explicit examples of computations using the formalism developed in section
\ref{sec:correls}, by computing the structure constants $g^M_{(r, s)}$ up to $r=2$ for two examples of four-point functions:
\begin{align}
  \label{eq:42}
  \left\langle V_{(\frac{1}{2}, 0)}^4 \right\rangle \qquad \text{and} \qquad \left\langle V_{P_1}V_{P_2}V_{P_3}V_{P_4} \right\rangle
\end{align}

\subsection{Example of \texorpdfstring{$\left\langle V_{(\frac{1}{2}, 0)}^4 \right\rangle$}{four spin operators}}

Let us first focus on the four-point function $\left\langle V_{(\frac{1}{2}, 0)}^4 \right\rangle$. In this case,
\begin{align}
\label{eq:54}
\dim \operatorname{Hom} \left( \Lambda_{(\frac{1}{2}, 0)}^{\times 4}, 1 \right) = 3 \ ,
\end{align}
with a basis indexed by the three combinatorial maps drawn in \eqref{eq:41}. For
$M \in \mathcal{M}_{0, 4}( \frac{1}{2}, \frac{1}{2}, \frac{1}{2}, \frac{1}{2})$, we denote
$\left\langle V_{(\frac{1}{2}, 0)}^4 \right\rangle^M$ the coefficient of
$\left\langle V_{(\frac{1}{2}, 0)}^4 \right\rangle \in \operatorname{Hom}\left( \Lambda_{(\frac{1}{2}, 0)}^{\times 4}, 1 \right)$
corresponding to the basis element $M$. In particular when $n \in \mathbb{N}$, we have the expansion
\begin{align}
\label{eq:55}
  \lim_{\text{critical}} \left\langle \prod_{i=1}^4 \sigma^{a_i}(x_i) \right\rangle
  = \delta^{a_1, a_2} \delta^{a_3, a_4} \left\langle V_{(\frac{1}{2}, 0)}^4 \right\rangle^{M_s}
  + \delta^{a_1, a_4} \delta^{a_2, a_3} \left\langle V_{(\frac{1}{2}, 0)}^4 \right\rangle^{M_t}  +
  \delta^{a_1, a_3} \delta^{a_2, a_4} \left\langle V_{(\frac{1}{2}, 0)}^4 \right\rangle^{M_u}  \ .
\end{align}
Let us now evaluate a few morphisms $g_{(r, s)}$ explicitly for this correlation function. We
use the expressions \eqref{eq:18} for the Jones--Wenzl projectors.
We evaluate the diagram:
\begin{align}
\label{eq:56}
  g_{(1, s)}^{(s)} = 
  \begin{tikzpicture}[scale=0.4]
    \node[bullet] at (0, -0.5) {};
    \node[bullet] at (0,  3.5) {};
    \node[bullet] at (3,  1.5) {};
    \node[bullet] at (9, -0.5) {};
    \node[bullet] at (9,  3.5) {};
    \node[bullet] at (6,  1.5) {};
    \draw (3, 0) rectangle (6, 3); \node at (4.5, 1.5) {$_{P_2(e^{i \pi s})}$};
    \draw[thick, red] (0, -0.5) to[out=0, in=-135] (3, 1.5);
    \draw[thick, red] (3, 1.5) to[out=135, in=0] (0, 3.5);
    \draw[thick, red] (6, 1.5) to[out=-45, in=180] (9, -0.5);
    \draw[thick, red] (6, 1.5) to[out=45, in=180]   (9, 3.5);
  \end{tikzpicture}
\end{align}
where
\begin{subequations}
  \begin{align}
    \label{eq:59}
    P_2(z) &= \frac{1}{2} ( 1 + z u) - \frac{1}{2(n+zw)} \left( e_1 + zu e_1 + e_2 + z u e_2 \right) \\
           &=
             \frac{1}{2} \left( \ 
             \begin{tikzpicture}[scale=0.4, baseline=0.3cm]
               \foreach \i in {0, 1}{ \foreach \j in {0, 2}{ \node[bullet] at (\i, \j) {}; } }
               \draw (0, 0) to (0, 2); \draw (1, 0) to (1, 2);
             \end{tikzpicture}
             + z \ 
             \begin{tikzpicture}[scale=0.4, baseline=0.3cm]
               \foreach \i in {0, 1}{ \foreach \j in {0, 2}{ \node[bullet] at (\i, \j) {}; } }
               \draw (0, 0) to[out=90, in=-90] (1, 2); \draw (1, 0) to[out=90, in=180] (1.5, 1);
               \draw (-0.5, 1) to[out=0, in=-90] (0, 2);
             \end{tikzpicture}
             \ \right) - \frac{1}{2(n + z w)}  \left( \ 
             \begin{tikzpicture}[scale=0.4, baseline=0.3cm]
               \foreach \i in {0, 1}{ \foreach \j in {0, 2}{ \node[bullet] at (\i, \j) {}; } }
               \draw (0, 0) to[out=90, in=90, looseness=2] (1, 0); \draw (0, 2) to[out=-90,
               in=-90, looseness=2] (1, 2);
             \end{tikzpicture}
             + z \ 
             \begin{tikzpicture}[scale=0.4, baseline=0.3cm]
               \foreach \i in {0, 1}{ \foreach \j in {0, 2}{ \node[bullet] at (\i, \j) {}; } }
               \draw (0, 0) to[out=90, in=90, looseness=2] (1, 0); \draw (0, 2) to[out=-90,
               in=0] (-0.5, 1.3); \draw (1.5, 1.3) to[out=180, in=-90] (1, 2);
             \end{tikzpicture} +
             \begin{tikzpicture}[scale=0.4, baseline=0.3cm]
               \foreach \i in {0, 1}{ \foreach \j in {0, 2}{ \node[bullet] at (\i, \j) {}; } }
               \draw (0, 0) to[out=90, in=0] (-0.5, 0.7); \draw (1.5, 0.7) to[out=180, in=90]
               (1, 0); \draw (0, 2) to[out=-90, in=0] (-0.5, 1.3); \draw (1.5, 1.3) to[out=180,
               in=-90] (1, 2);
             \end{tikzpicture}
             + z \ 
             \begin{tikzpicture}[scale=0.4, baseline=0.3cm]
               \foreach \i in {0, 1}{ \foreach \j in {0, 2}{ \node[bullet] at (\i, \j) {}; } }
               \draw (0, 0) to[out=90, in=0] (-0.5, 0.7); \draw (1.5, 0.7) to[out=180, in=90]
               (1, 0); \draw (0, 2) to[out=-90, in=-90, looseness=2] (1, 2);
             \end{tikzpicture}
             \ \right) \ .
  \end{align}
\end{subequations}
Here $w = w_s$ denotes the weight of loops surrounding insertions 1 and 2.  Plugging
\eqref{eq:59} into \eqref{eq:56} we find
\begin{align}
\label{eq:60}
g_{(1, s)}^{(s)} = \frac{1}{2} \left( M_t + z M_u \right) - \frac{1+z}{n + zw} M_s \ , \quad z = e^{i \pi s} \ .
\end{align}
To obtain $g_{(2, s)}$ we must evaluate the diagram
\begin{align}
  g_{(2, s)}^{(s)} = 
  \begin{tikzpicture}[scale=0.4]
    \node[bullet] at (0, -0.5) {};
    \node[bullet] at (0,  3.5) {};
    \node[bullet] at (3,  1.5) {};
    \node[bullet] at (9, -0.5) {};
    \node[bullet] at (9,  3.5) {};
    \node[bullet] at (6,  1.5) {};
    \draw (3, 0) rectangle (6, 3); \node at (4.5, 1.5) {$_{P_4(e^{i \pi s})}$};
    \draw[thick, red] (0, -0.5) to[out=0, in=200] (3, 1.5);
    \draw[thick, red] (3, 1.5) to[out=235, in=0] (0, -1) to[out=180, in=200, looseness=2] (0, 0)
    to[out=20, in=180] (3, 1.5);
    \draw[thick, red] (6, 1.5) to[out=-55, in=180] (9, -1) to[out=0, in=-20, looseness=2] (9, 0)
    to[out=160, in=0] (6, 1.5);
    \draw[thick, red] (3, 1.5) to[out=160, in=0] (0, 3.5);
    \draw[thick, red] (6, 1.5) to[out=-20, in=180] (9, -0.5);
    \draw[thick, red] (6, 1.5) to[out=20, in=180]   (9, 3.5);
  \end{tikzpicture} \ .
\end{align}
We proceed term by term. Denoting $p = P_{\Lambda_{(2, s)}}^{\Lambda_{(\frac{1}{2}, 0)} \times \Lambda_{(\frac{1}{2}, 0)}}
= \begin{tikzpicture}[scale=0.4, baseline]
  \foreach \i in {0, 1, 2, 3}{
    \node[bullet] at (\i, 0) {};
    \draw (0, 0) to[out=-90, in=-90, looseness=2.5] (2, 0);
    \draw (1, 0) to (1, -1);
    \draw (3, 0) to (3, -1);
  }
\end{tikzpicture}$
\begin{subequations}
  \label{eq:g20terms}
  \begin{align}
    p^{\dagger} (\sum z^{-k}u^k) p &= w (M_t + z^2M_u)  + 2 \Re z M_s\\
    p^{\dagger} (\sum z^{-k}u^k \sum e_i) p &= 4 ( 1+\Re z) (M_t + z^2 M_u) \\
    p^{\dagger} (\sum z^{-k}u^k \sum e_i e_{i+1}) p &= 2(1+z^{-1})^2(M_t + z^2M_u)
  \end{align}
\end{subequations}
The diagrams that appear in $P_4$ are the diagrams $R_4^{\dagger} R_4$ \eqref{eq:37}. These have no
through-line, hence they are proportional to $M_s$: $p^{\dagger} R_4^{\dagger} R_4 p = (R_4p)^2 M_s = \delta_{z,1}(2-n)^2 M_s$. Thus, we find
\begin{align}
\label{eq:61}
  g^{(s)}_{(2, s)} =
  & \left(  \frac{1}{2} \Re z - 2\delta_{z, 1} \frac{(n-2)^2}{(n^2-4)(w - n^2 + 2)} \right) M_s \nonumber\\
  & \quad + \left(\frac{1}{4}w + \frac{n(1 + \Re z)}{2(1+z^2) - n^2} + \frac{4 \delta_{z, 1}}{n^2-4} \right)(M_t + z^2 M_u) \ .
\end{align}
In order to compare with the results of \cite[eq. (3.32)]{nrj23}, we must be careful that
\cite{nrj23} uses a different normalisation for the two-point structure constant. The two
normalisations are related by 
\begin{align}
\label{eq:62}
D^{\text{ref}}_{(r, s)} = \frac{C_{12(r, s)} C_{(r, s)34}}{C_{\text{id}(r, s)(r,s)} \kappa_{(r, s)}}
  \ ,
\end{align}
where $D^{\text{ref}}$ is the normalisation defined in \cite[sec. 1.2]{nrj23}, while $\kappa_{(r,
  s)}$ is given by \cite[eq. (3.27)]{rrj25}:
\begin{align}
\label{eq:63}
 \kappa_{(r,s)} \ \underset{r\geq 1}{=}\ \frac{2^{2\lfloor r + \frac12 \rfloor -1}}{\sin\pi\left(r-\lfloor r\rfloor+s\right)} \prod_{j=1-r}^{r-1} \sin \pi(\beta^2 j +s) \ .
\end{align}
Our results thus agree with the numerical results of \cite{nrj23} if and only if
\begin{align}
\label{eq:64}
g^{(s), M_x}_{(r, s)} = \frac{1}{\kappa_{(r, s)}} \left( d^{(x)}_{(r, s)} + \frac{1}{w - w_{(r, s)}}
  \mathop{\mathrm{Res}}_{w = w_{(r, s)}} \frac{D^{(x)}_{(r, s)}}{D^{\text{ref}, (x)}_{(r, s)}}
  \right) \ , \forall x \in \{s, t, u\} \ .
\end{align}
The residue is given by \cite[(2.57)]{nrj23}. The formulas \eqref{eq:60} and \eqref{eq:61} indeed
reproduce the polynomials $d_{(r, s)}$ of \cite[(3.32a-c), (3.32i-m)]{nrj23} and all associated
residues.

Note also that by construction,
$g^{(s), \left\langle V_{(\frac{1}{2}, 0)}^4 \right\rangle}_{(r, s)}$ can be written in terms of
$M_t + z^rM_u = M_t + (-1)^{rs} M_u$, since
$u^r P_{2r}(e^{i \pi s}) = z^r P_{2r}(e^{i \pi s}) = (-1)^{rs} P_{2r}(e^{i \pi s})$, and $u^r$
exchanges the fields $V_3$ and $V_4$ if they are identical, thus exchanging $M_t$ and $M_u$.
This is in agreement with the constraint $d^{(t)}_{(r, s)} = (-1)^{rs}d^{(u)}_{(r, s)}$
\cite[(3.31)]{nrj23}, which is a necessary condition for the correlation function to be
invariant under the exchange of the fields $V_3$ and $V_4$.

\subsection{Example of \texorpdfstring{$\left\langle V_{P_1} V_{P_2} V_{P_3} V_{P_4} \right\rangle$}{four
    diagonal fields}}
\label{subsec:VPs}

Our second example is the four-point function of four diagonal fields
$\left\langle V_{P_1} V_{P_2} V_{P_3} V_{P_4} \right\rangle$. Recall that a diagonal field $V_P$ changes the
weight of loops surrounding its point of insertion to be $w = 2\cos( 2\pi \beta P)$ instead of $n =
-2\cos(\pi \beta^2)$. In the correlation function of four diagonal fields, loops can thus take 8
different weights: $w_i$, $i=1, \dots, 4$ for loops surrounding an insertion, $w_x$, $x \in \{s,
t, u\}$ for loops surrounding the points $(12)$, $(14)$ and $(13)$ respectively, and the weight
$n$ of contractible loops.

The unique three-point combinatorial map in $\mathcal{M}_{0, 3}(0, 0, r)$ is
\begin{align}
\label{eq:65}
\begin{tikzpicture}[scale=0.5]
\node[cross out, draw, inner sep=2pt] at (0, 0) {};
\node[cross out, draw, inner sep=2pt] at (0, 2) {};
\node[cross out, draw, inner sep=2pt] at (2, 1) {};
\node[left] at (0, 0) {$_{V_{P_1}}$};
\node[left=0.3cm] at (0, 2) {$_{V_{P_2}}$};
\node[right] at (2, 1) {$_{V_{(r, s)}}$};
\draw[red] (2, 1) to[out=140, in=0] (0, 3)
to[out=180, in=180, looseness=2] (0, 1)
to[out=0, in=180] (2, 1);
\draw[red] (2, 1) to[out=160, in=0] (0, 2.3)
to[out=180, in=180, looseness=2] (0, 1.7)
to[out=0, in=180] (2, 1);
\node[red] at (-0.7, 2) {$_{\dots}$};
\end{tikzpicture} \ ,
\end{align}
where there are $r$ loops. There is also a unique combinatorial map in $\mathcal{M}_{0, 4}(0, 0, 0, 0)$,
so we can write the coefficients $g_{(r, s)}$ for this correlation function as numbers instead
of morphisms.

\subsubsection{Case \texorpdfstring{$r=1$}{of two legs}}

In the case $r=1$, we compute:
\begin{align}
\label{eq:66}
  g^{(s)}_{(1, s)} =
  &\frac{1}{2} \left(  \ 
  \begin{tikzpicture}[scale=0.4, baseline=0.3cm]
    \node[cross out, draw, inner sep=2pt] at (0, 0) {};
    \node[cross out, draw, inner sep=2pt] at (0, 2) {};
    \node[cross out, draw, inner sep=2pt] at (3, 0) {};
    \node[cross out, draw, inner sep=2pt] at (3, 2) {};
    \draw[red] (2, 1.2) to (1, 1.2) to[out=180, in=0] (0, 2.5) to[out=180, in=180, looseness=2] (0, 1.5)
    to[out=0, in=180] (1, 0.8)
    to (2, 0.8) to[out=0, in=180] (3, 1.5) to[out=0, in=0, looseness=2] (3, 2.5) to[out=180, in=0] (2, 1.2);
  \end{tikzpicture} + z \
  \begin{tikzpicture}[scale=0.4, baseline=0.3cm]
    \node[cross out, draw, inner sep=2pt] at (0, 0) {};
    \node[cross out, draw, inner sep=2pt] at (0, 2) {};
    \node[cross out, draw, inner sep=2pt] at (3, 0) {};
    \node[cross out, draw, inner sep=2pt] at (3, 2) {};
    \draw[red] (2, 0.8) to[out=180, in=0] (1, 1.2) to[out=180, in=0] (0, 2.5) to[out=180, in=180, looseness=2] (0, 1.5)
    to[out=0, in=180] (1, 0.8);
    \draw[red] (1, 0.8) to[out=0, in=180] (1.5, -1);
    \draw[red, dotted] (1.5, -1) to[out=0, in=180] (1.5, 3);
    \draw[red] (1.5, 3) to[out=0, in=180] (2, 1.2);
    \draw[red] (2, 0.8) to[out=0, in=180] (3, 1.5) to[out=0, in=0, looseness=2] (3, 2.5) to[out=180, 
    in=0] (2, 1.2);
  \end{tikzpicture}
    \  \right) \nonumber \\
  & \quad - \frac{1}{2(n + zw_s)} \left(
  \begin{tikzpicture}[scale=0.4, baseline=0.3cm]
    \node[cross out, draw, inner sep=2pt] at (0, 0) {};
    \node[cross out, draw, inner sep=2pt] at (0, 2) {};
    \node[cross out, draw, inner sep=2pt] at (3, 0) {};
    \node[cross out, draw, inner sep=2pt] at (3, 2) {};
    \draw[red] (1, 1.2) to[out=180, in=0] (0, 2.5) to[out=180, in=180, looseness=2] (0, 1.5)
    to[out=0, in=180] (1, 0.8) to[out=0, in=0, looseness=2] (1, 1.2);
    \draw[red] (2, 1.2) to[out=180, in=180, looseness=2] (2, 0.8) to[out=0, in=180] (3, 1.5) to[out=0, in=0, looseness=2] (3, 2.5) to[out=180, 
    in=0] (2, 1.2);
  \end{tikzpicture} + z \ \begin{tikzpicture}[scale=0.4, baseline=0.3cm]
    \node[cross out, draw, inner sep=2pt] at (0, 0) {};
    \node[cross out, draw, inner sep=2pt] at (0, 2) {};
    \node[cross out, draw, inner sep=2pt] at (3, 0) {};
    \node[cross out, draw, inner sep=2pt] at (3, 2) {};
    \draw[red] (1, 1.2) to[out=180, in=0] (0, 2.5) to[out=180, in=180, looseness=2] (0, 1.5)
    to[out=0, in=180] (1, 0.8) to[out=0, in=0, looseness=2] (1, 1.2);
    \draw[red] (2, 1.2) to[out=180, in=0] (1.5, 3);
    \draw[red] (1.5, -1) to[out=0, in=180] (2, 0.8);
    \draw[red, dotted] (1.5, -1) to[out=180, in=180, looseness=0.1] (1.5, 3);
    \draw[red] (2, 0.8) to[out=0, in=180] (3, 1.5) to[out=0, in=0, looseness=2] (3, 2.5) to[out=180, 
    in=0] (2, 1.2);
  \end{tikzpicture} + \dots
    \right) \nonumber \\
  &= \frac{1}{2}(w_t + zw_u) - \frac{1}{2(n+zw_s)} \left( (w_2 w_3 + w_1 w_4) + z (w_2w_4 + w_1 w_3) \right)
\end{align}

\subsubsection{Case \texorpdfstring{$r=2$}{of four legs}}

In the case of four legs in the channel, the computation is more involved. We can simplify it by
using symmetries of the link patterns:
\begin{align}
\label{eq:67}
  u^2 | V_{P_1} \times V_{P_2} \rangle = u^2 \  \cdot \
  \begin{tikzpicture}[scale=0.7]
    \foreach \i in {0, 1, 2, 3} {
      \node[bullet] at (\i, 0) {};
    }
    \node[draw, cross out, inner sep=2pt] at (0.5, -0.2) {};
    \node[above=-1pt] at (0.5, -0.2) {$_{V_{P_1}}$};
    \draw (0, 0) to[out=-90, in=-90, looseness=2] (1, 0);
    \node[draw, cross out, inner sep=2pt] at (2.5, -0.2) {};
    \node[above=-1pt] at (2.5, -0.2) {$_{V_{P_2}}$};
    \draw (2, 0) to[out=-90, in=-90, looseness=2] (3, 0);
  \end{tikzpicture} = | V_{P_2} \times V_{P_1} \rangle \ .
\end{align}
Since $u^2$ also swaps the $t$ and $u$ channels, we arrive at
\begin{align}
\label{eq:68}
  4g^{(s)}_{(2, s)}
  &= w_t^2 + z^2 w_u^2 + z(1+z^2)w_s \nonumber\\
  &\quad - \frac{n}{n^2 - 2(1+z^2)}\Big[w_t(w_2w_3+w_1w_4)+ z^2 w_u(w_2w_4 + w_1w_3) + 2(1+z^2)\big(z^{-1}(w_1w_2 + w_3w_4) + n)\big)
    \Big] \nonumber\\
  &\quad + \frac{1+z^2}{n^2 - 4} \Big[ 2\sum_{i=1}^4w_i^2 +
    z(w_t(w_2w_4+w_1w_3) +w_u(w_2w_3 + w_1w_4) + 4w_s) \Big] \nonumber\\
  &\quad +\frac{1+z^2}{(n^2-4)(n^2 - 2 - zw_s)} \big[2w_s + z(w_1^2 + w_2^2) - n(w_1w_2+zn)\big]
    \big[(12) \leftrightarrow (34)] \ ,
\end{align}
where the factor $(12) \leftrightarrow (34)$ is identical to the factor in the previous bracket, but replacing
$w_1 \leftrightarrow w_2$, $w_3 \leftrightarrow w_4$. These results agree with the numerical results of
\cite[eq. (3.7a-f)]{nrj23}.

\section*{Conclusion}
\addcontentsline{toc}{section}{Conclusion}

\subsubsection{Global symmetry}

We have shown that the global $\mathcal{O}_{\bullet}(n)$ symmetry of loop models accounts for the unusual
factors appearing in the conformal block decompositions \eqref{eq:36}. A key feature of our
construction is that the representations $\Lambda_{(r, s)}$ of the global symmetry \eqref{eq:11} are
independent of $L$. This allows the action of the global symmetry in the CFT to be studied
directly in the lattice model, and allows us to express the structure constants $g_{(r, s)}$ of
the CFT in terms of fusion diagrams in the periodic Temperley--Lieb algebra as in \eqref{eq:57},
\eqref{eq:58}.

\subsubsection{General correlation functions and modular tensor category}

Our formula can naturally be generalised to $N$ point functions on Riemann surfaces of genus
$g$: we conjecture that images of the periodic Jones--Wenzl projectors defined by the relations
\eqref{eq:17} are the simple objects of an infinite modular tensor-category structure. The
non-zero fusion spaces in this category all have dimension 1 due to the uniqueness of three-point
combinatorial maps \eqref{eq:43}, and the fusion diagrams can be evaluated by diagrammatic
rules, see section \ref{sec:examples} for examples. In this formalism, the diagrammatic formula
\eqref{eq:58} is written as a fusion diagram:
\begin{align}
\label{eq:79}
g_{(r, s)}^{\left\langle \prod_{i=1}^4 V_{(r_i, s_i)} \right\rangle, (s)} = \begin{tikzpicture}[scale=0.5]
 \draw (0, 0) -- (1, 1);
 \draw (0, 2) -- (1, 1);
 \draw (1, 1) -- (2, 1);
 \draw (2, 1) -- (3, 0);
 \draw (2, 1) -- (3, 2);
 \node[left] at (0, 0)    {$_{(r_1, s_1)}$};
 \node[left] at (0, 2)    {$_{(r_2, s_2)}$};
 \node[right] at (3, 2)   {$_{(r_3, s_3)}$};
 \node[right] at (3, 0)   {$_{(r_4, s_4)}$};
 \node[above] at (1.5, 1) {$_{(r,   s)  }$};
\end{tikzpicture} \ .
\end{align}
The coefficients for torus one-point functions are
\begin{align}
\label{eq:80}
g_{(r, s)}^{\left\langle V_{(r_1, s_1)} \right\rangle} = \begin{tikzpicture}[scale=0.5]
  \draw (0, 0) -- (1, 0);
  \draw (1.5, 0) circle (0.5cm);
  \node[left] at (0, 0) {$_{(r_1, s_1)}$};
  \node[right] at (2, 0) {$_{(r, s)}$};
\end{tikzpicture} \ .
\end{align}
The formula \eqref{eq:80} has been checked to agree with numerical bootstrap results on a few
examples in \cite{pr_thesis}.

More generally, we conjecture that on a Riemann surface $\Sigma_{g, N}$ of genus $g$ with $N$ punctures, 
\begin{align}
\label{eq:81}
\left\langle \prod_{i=1}^N V_{(r_i, s_i)} \right\rangle^{\Sigma_{g, N}} = \sum_{V_1, \dots, V_C} D_{V_1, \dots, V_C}
  g_{V_1, \dots, V_C} \mathcal{G}_{V_1, \dots, V_C}(x) \ ,
\end{align}
where $C=3g-3+N$ denotes the number of conformal moduli of $\Sigma_{g, N}$,
$x = (x_1, \dots, x_C)$ denotes the conformal moduli of $\Sigma_{g, N}$, $D_{V_1, \dots, V_C}$ is the
product of the three-point structure constants on each pair of pants,
$\mathcal{G}_{V_1, \dots, V_C}(x)$ are the conformal blocks on $\Sigma_{g, N}$ in the chosen channel
decomposition, the coefficients $g_{V_1, \dots, V_C}$ are the fusion diagrams corresponding to
the chosen channel decomposition, and the indices $V_1, \dots, V_C$ all run over the spectrum
$V_{(r, s)}$, $(r, s) \in \tfrac{1}{2} \mathbb{N} \times (\frac{1}{r} \mathbb{Z} \cap (-1, 1])$. For instance, we expect the partition
function of loop models on a surface of genus 2 to be given by
\begin{align}
\label{eq:85}
  Z(g=2, x_1, x_2, x_3) = \sum_{V_1, V_2, V_3} \frac{(C_{123})^2}{C_{\text{id}11}C_{\text{id}22}C_{\text{id}33}} 
  \ \begin{tikzpicture}[scale=0.4, baseline=-0.15cm]
    \draw (0, 0) circle (1cm);
    \draw (-1, 0) -- (1, 0);
    \node[above=-3pt] at (0, 1)  {$_{V_1}$};
    \node[above=-4pt] at (0, 0)  {$_{V_2}$};
    \node[above=-3pt] at (0, -1) {$_{V_3}$};
  \end{tikzpicture} \ 
  \mathcal{G}_{V_1, V_2, V_3}(x_1, x_2, x_3) \ ,
\end{align}
since $\Sigma_{2, 0}$ has $C = 3$ conformal modules.

In order to show that this formulation is consistent, and efficiently compute the fusion
diagrams, one should generalise the construction of \cite{KauffmanLins1994} to the case of the
periodic Temperley--Lieb algebra, i.e. show that the fusion diagrams defined by the diagrammatic
rules obey a number of identities needed in the definition of a modular tensor category, in
particular that its $F$-symbols, defined by the diagrams of \eqref{eq:83} satisfy the pentagon
identity
\begin{align}
\label{eq:83}
 {(F^{V_1V_2V_3}_{V_4})^{V'}}_V
      &= \begin{tikzpicture}[scale=0.6]
        \draw (0, 0) circle (1cm);
        \draw (0, 0) -- (0, 1);
        \pgfmathsetmacro{\y}{sqrt(3)}
        \node[left = -2pt] at (-\y / 2, 0.5) {$_{V_4}$};
        \node[right = -2pt] at (\y / 2, 0.5) {$_{V'}$};
        \node[below = -2pt] at (0, -1) {$_{V_3}$};
        \draw (0, 0) -- (0, 1);
        \draw (0, 0) -- (-\y / 2, -0.5);
        \draw (0, 0) -- (\y / 2, -0.5);
        \node[left=-3pt] at (0, 0.5) {$_{V_1}$};
        \node[below=-5pt] at (-0.25, -\y / 4) {$_V$};
        \node[above=-1pt] at ( 0.5, -\y / 4) {$_{V_2}$};
      \end{tikzpicture} \quad .
\end{align}
Computing the $F$-symbols and proving such identities is challenging, given that the category
has an infinite number of simple objects. To make progress in this direction, a better
understanding of the structure of the periodic Jones--Wenzl projectors \eqref{eq:18} is required.

Because of the difficulty of evaluating fusion diagrams, we have presented only a few examples of
the formula \eqref{eq:57} in this paper. We note however that our construction can also be extended to the case of 
boundary loop models, for which the periodic Jones--Wenzl projectors are replaced by the
usual Jones--Wenzl projectors. This makes it possible to compute the $g$ factors and the  disk two-point functions in
closed form - a calculation  which will be presented elsewhere.

\subsubsection{Operator Product Expansions}

Our results confirm that the theory describing the continuum limit of critical loop models does
not have an OPE in the usual sense, since the coefficients $g^M_{(r, s)}$ depend on the four
external fields, and cannot be factorised. Instead, our results show that OPE coefficients must
be interpreted as morphisms $\Lambda_1 \times \Lambda_2 \to \Lambda_3$, instead of numbers. The structure constants are
obtained by composing these morphisms together via Jones--Wenzl projectors \eqref{eq:57}.

An axiomatic framework to account for this weaker notion of OPE was developed in
\cite{rib26}. In this work, the author shows that the consistency of general correlation
functions can be deduced from the consistency of sphere four-point functions. This is consistent
with our algebraic construction, since in our case consistency of general correlation functions
can be deduced from the consistency of the $F$-symbols, which is equivalent to consistency of
four-point functions.

\subsubsection{Other generalisations}

The formalism developed in this paper suggests what are the necessary objects to build CFTs for
more complicated geometrical statistical models. In particular, based on the recently proven
cellularity of the $A_2$ web algebra \cite{gjl26}, we expect correlation functions of the spider
web models \cite{lgj21} to be given by formulas similar to \eqref{eq:81}, with the coefficients
$g$ replaced by fusion diagrams built from the $A_2$ web algebra.

Another natural question raised by our work is how to relate our solution of the 2D $O(n)$ model
to known results about the $O(n)$ CFT in general spacetime dimensions. The extended $O(n)$
symmetry is only a feature of the 2D theory, since it relies on the non-crossing of loops. A
first step could be to find a 2D CFT with only $O(n)$ symmetry, but this problem seems difficult
to tackle with current methods.

\section*{Acknowledgments}
\addcontentsline{toc}{section}{Acknowledgments}

We thank Max Downing, Rongvoram Nivesvivat and Sylvain Ribault for several years of
collaborations and discussions on topics related to loop models. PR warmly thanks Sylvain
Ribault for co-supervising his Ph.D. thesis, which led to the present work.

JJ and PR are supported by the French Agence Nationale de la Recherche (ANR) under grant
ANR-21-CE40-0003 (project CONFICA).

The Large Language Model GPT6 was used for stylistic improvements to this article, after a first
version of the manuscript was finished. This model was not used in the derivation of any of the
results.
 
\printbibliography[heading=bibintoc]

\end{document}